%% file: FDTD_QE_main.tex
\documentclass[aps,prx,twocolumn,superscriptaddress,longbibliography,amsmath,amssymb,floatfix]{revtex4-2}
\usepackage[table]{xcolor}
\usepackage{multirow}
\usepackage{array}
\usepackage{hhline}

\usepackage{graphicx}

\usepackage[separate-uncertainty = true,multi-part-units=single]{siunitx}
\usepackage[version=4,arrows=pgf-filled,
textfontname=sffamily,
mathfontname=mathsf]{mhchem}

\usepackage[utf8]{inputenc}
\usepackage{amssymb,amsmath}
\usepackage{tabularx}
\usepackage{booktabs}
\usepackage{tabularx}
\usepackage{systeme}
\usepackage{hyperref}
\usepackage{cleveref}
\usepackage{stfloats}

\usepackage[bbgreekl]{mathbbol}
\usepackage{mathrsfs}
\usepackage[scr=esstix,cal=boondox]{mathalfa} 
\usepackage{bm}
\usepackage{amsmath}
\usepackage{upgreek}

\newcommand{\graycell}{%
	\multicolumn{1}{>{\columncolor{gray!25}[\tabcolsep][\tabcolsep]}c|}{\strut}%
}

\newcommand{\vect}[1]{\boldsymbol{#1}}
\renewcommand{\Re}{\mathop{\rm Re}}
\renewcommand{\Im}{\mathop{\rm Im}}
\newcommand{\epsp}{\varepsilon_\perp}
\newcommand{\epspa}{\varepsilon_\parallel}
\newcommand{\kp}{k_\parallel}
\newcommand{\qo}{q_z^{\rm o}}
\newcommand{\qe}{q_z^{\rm e}}

\newcommand{\qoz}{q_{0z}}
\newcommand{\kzero}{k_0}

\usepackage[normalem]{ulem}

\newcommand{\addMisha}[1]{\textcolor{magenta}{#1}}

\begin{document}
\title{Photoluminescence of zero-dimensional emitters in anisotropic two-dimensional heterostructures}

\input{Sections/00a-authors}
\begin{abstract}
\input{Sections/00b-abstract}
\end{abstract}

\maketitle 

\input{Sections/01-introduction}
\input{Sections/02-simulated_structure}
\input{Sections/03-QE}
\input{Sections/04-FDTD}
\input{Sections/05-model_cases}
\input{Sections/06-experimental_cases}

\input{Sections/07-conclusion}
\input{Sections/08-acknowledgements}

\input{Sections/09-Appendix}

\newpage
\bibliography{references}

\end{document}

%% file: Sections/00a-authors.tex
\author{Cora Crunteanu-Stanescu}
\affiliation{Universit\'e de Toulouse, INSA-CNRS-UPS, LPCNO, 135 Av. Rangueil, 31077 Toulouse, France}
\author{Mikhail M. Glazov}
\thanks{Corresponding author: mglazov@gmail.com, jean-michel.gerard@cea.fr, cerobert@insa-toulouse.fr}
\affiliation{Ioffe Institute, Russian Academy of Sciences, 194021 St. Petersburg, Russia}
\author{Jean-Michel Gérard}
\thanks{Corresponding author: mglazov@gmail.com, jean-michel.gerard@cea.fr, cerobert@insa-toulouse.fr}
\affiliation{Université Grenoble Alpes, CEA, Grenoble INP, IRIG, PHELIQS, 38000 Grenoble, France}
\author{Jules Fraunié}
\affiliation{Universit\'e de Toulouse, INSA-CNRS-UPS, LPCNO, 135 Av. Rangueil, 31077 Toulouse, France}
\author{Thomas Blon}
\affiliation{Universit\'e de Toulouse, INSA-CNRS-UPS, LPCNO, 135 Av. Rangueil, 31077 Toulouse, France}
\author{Thomas Poirier}
\affiliation{Tim Taylor Department of Chemical Engineering, Kansas State University, Manhattan, Kansas 66506, USA}
\author{James H. Edgar}
\affiliation{Tim Taylor Department of Chemical Engineering, Kansas State University, Manhattan, Kansas 66506, USA}
\author{Vincent Jacques}
\affiliation{Laboratoire Charles Coulomb, Universit\'e de Montpellier and CNRS, 34095 Montpellier, France}
\author{Cedric Robert}
\thanks{Corresponding author: mglazov@gmail.com, jean-michel.gerard@cea.fr, cerobert@insa-toulouse.fr}
\affiliation{Universit\'e de Toulouse, INSA-CNRS-UPS, LPCNO, 135 Av. Rangueil, 31077 Toulouse, France}

%% file: Sections/00b-abstract.tex
Abstract: Calculating the photoluminescence intensity of zero-dimensional emitters embedded in two-dimensional materials is of prime importance for determining their brightness. In this work, we develop an analytical classical electromagnetic model for zero-dimensional emitters embedded in heterostructures containing both isotropic and anisotropic (birefringent) media. We validate the model against Finite-Difference Time-Domain (FDTD) simulations and demonstrate that birefringence significantly affects the results when emitters are in close proximity to absorbing layers, while our model reproduces FDTD results with minimal computational resources. Finally, we compare our simulations with experimental data and elucidate the origins of photoluminescence enhancement and quenching in practical device structures.

%% file: Sections/01-introduction.tex
\section{Introduction}
Zero-dimensional (0D) light emitters have become a cornerstone of quantum technologies. The field originated in the 1970s with the first demonstrations of single-atom emission \cite{kimble_photon_1977}, followed by breakthroughs in realization of single-photon sources across a broad range of solid-state systems---molecules and rare-earth ions in crystals, color centers in semiconductors, and both colloidal and epitaxial quantum dots \cite{fox_solid-state_2025}. More recently, two-dimensional (2D) materials have emerged as a highly promising platform for 0D emitters, offering both potential for seamless integration with solid-state devices and the ability to position emitters near the surface \cite{aharonovich_quantum_2022,vogl_defects_2026}. In 2D materials, single-photon emitters (SPEs) have been realized through multiple approaches. In semiconducting transition metal dichalcogenides, SPEs arise from intrinsic crystalline defects \cite{perebeinos_two_2015}, irradiation processes \cite{dash_quantum_2025}, strain engineering \cite{branny_deterministic_2017}, or nanoindentation \cite{rosenberger_quantum_2019}. Meanwhile, wide-bandgap 2D materials host a diverse range of color centers with emission spanning the ultraviolet to near-infrared spectrum \cite{aharonovich_quantum_2022,vogl_defects_2026,liu_experimental_2025,vaidya_coherent_2025}. Among these, hexagonal boron nitride (hBN) stands out as a leading platform for quantum emitter development due to its stability and widespread adoption in the 2D materials community \cite{mayorov_micrometer-scale_2011,cadiz_excitonic_2017}.
In hBN, different color centers exhibit complementary properties. Boron vacancies ($V_B$) possess optically addressable spin states for quantum sensing but suffer from low intrinsic quantum yield \cite{fraunieNonradiativeEnergyTransfer2026}. Blue centers (B-centers) and UV carbon dimers are bright, narrow-linewidth emitters with reproducible optical properties across defects, yet they lack spin functionality \cite{fournier_position-controlled_2021,plo_isotope_2025}. Recently identified two-point defects (spin-pairs), likely carbon-related, combine readable spin properties with single-photon emission, though the emission wavelength is not reproducible and varies from green to red between individual defects \cite{scholten_multi-species_2024,robertson_charge_2025}. Additionally, hBN flakes have recently been demonstrated as an ideal surface for grafting spin-active fluorescent molecules, significantly enhancing their photostability \cite{zheng_surface-scaffolded_2026,zhou_optically_2026}.

For any quantum emitter, a key objective is to maximize its brightness, defined as the collected photoluminescence (PL) intensity per unit excitation intensity. Brightness depends on three key factors: absorption efficiency, the balance between radiative and non-radiative decay rates, and collection efficiency. While some of these factors are intrinsic to the emitter itself, others can be engineered through its environment. For example, embedding the emitter in a cavity structure can enhance the radiative rate via the Purcell effect \cite{purcell_1946,goy_observation_1983,gerard_enhanced_1998}, while proximity to an absorbing layer can introduce an additional non-radiative decay channel through Förster resonant energy transfer (FRET) \cite{forster_zwischenmolekulare_1948}. Furthermore, well-designed reflective layers can both enhance absorption for a given excitation power and optimize the radiation pattern, thereby increasing the light collected by the microscope objective.

These optical properties can generally be calculated using numerical simulations, such as the Finite Difference Time Domain (FDTD) method. However, these simulations often rely on commercial software, where subtle effects may be overlooked if the simulation parameters are not carefully chosen.
Simulating the optical properties of quantum emitters in 2D materials with FDTD methods presents intrinsic challenges: 2D materials are often integrated into van der Waals (vdW) heterostructures and supported by substrates covered with 3D dielectric films. Consequently, layer thicknesses vary from sub-nanometer scales (for 2D monolayers) to several hundred nanometers (for 3D films). This wide range requires ultra-fine meshing over a large simulation volume, significantly increasing computational time. Moreover, FDTD models each layer as a slab with a given thickness and complex refractive index, an approach that may not adequately capture the optical properties of single 2D layers, as demonstrated for graphene \cite{merano_fresnel_2016} and semiconductor quantum wells hosting exciton resonances \cite{ivchenko225}.

In contrast, analytical models are often restricted to very simple geometries, such as an emitter in vacuum or embedded in a dielectric on top of a reflective mirror \cite{worthing_modification_1999,chance_molecular_1978,alivisatos_electronic_1987,hinds_cavity_1990,benisty_method_1998}. An additional critical question arises when dealing with emitters in 2D materials: does the natural optical anisotropy of vdW crystals influence emission and collection rates? To address this, we present an Analytic Classical Electromagnetic  (ACE) model that calculates the PL intensity of any quantum emitter embedded in planar structures comprising both 2D and 3D materials. In particular, we fully account for the birefringent properties of vdW crystals and show that they play a significant role in the presence of an absorbing layer. We validate our model by comparing it with FDTD simulations on test cases, demonstrating perfect agreement when ultra-fine meshing is employed. Finally, we compare our analytical results with experimental data on emission of boron vacancy centers in hexagonal boron nitride and demonstrate that our model can be used to design structures that maximize the brightness of any quantum emitter in 2D materials.

This paper is organized as follows. In Sec.\ref{simulated_structure}, we introduce the general geometry of the simulated structure and define the relevant rates for PL intensity calculations. In Sec.\ref{QEM}, we present our analytical model. In Sec.\ref{FDTD}, we show how to properly extract the collected and total emitted rates using the FDTD method. In Sec.\ref{model_cases}, we compare the results of our ACE model with FDTD calculations across various test cases. Finally, in Sec.~\ref{Experimental_cases}, we apply our ACE model to hBN flakes with boron vacancies in multiple structures and benchmark the results against both our experimental data and literature reports. We summarize our conclusions and give practical perspectives in Sec. \ref{conclusion}.

%% file: Sections/02-simulated_structure.tex
\section{Simulated structure} \label{simulated_structure}
While spontaneous emission itself is a pure quantum effect, which can only be understood through a quantum treatment of both matter states and of the electromagnetic field, alterations of the spontaneous emission properties induced by the emitter’s environment can be rigorously predicted from classical electromagnetic calculations in the weak coupling regime of cavity quantum electrodynamics. As for a classical dipole antenna, the dipole is driven by its own field, after reflection by the environment. Historically, this key principle, that is nowadays known as the quantum-classical analogy \cite{novotny_principles_2012}, was first explicitly used by E.M. Purcell in his seminal paper, where the emitter was treated as an electric dipole, and the metallic nanoparticle to which it was coupled as a tiny electrical circuit \cite{purcell_1946}. Years later, Drexhage and coworkers have experimentally observed spontaneous emission alteration induced by the emitter’s environment, by placing fluorescent dye molecules at a precisely controlled distance above a planar metallic mirror \cite{drexhage_variation_1968}. They observed both quenching due to non-radiative energy transfer to the metal at short distances, and a damped oscillation as a function of distance resulting from the dipole interaction with its image dipole in the mirror. Crucially, both behaviors are perfectly understood on the basis of classical electrodynamic calculations, provided all interfaces present in the system are taken into account \cite{worthing_modification_1999}.

\begin{figure}[h!]
	\includegraphics[width=\linewidth]{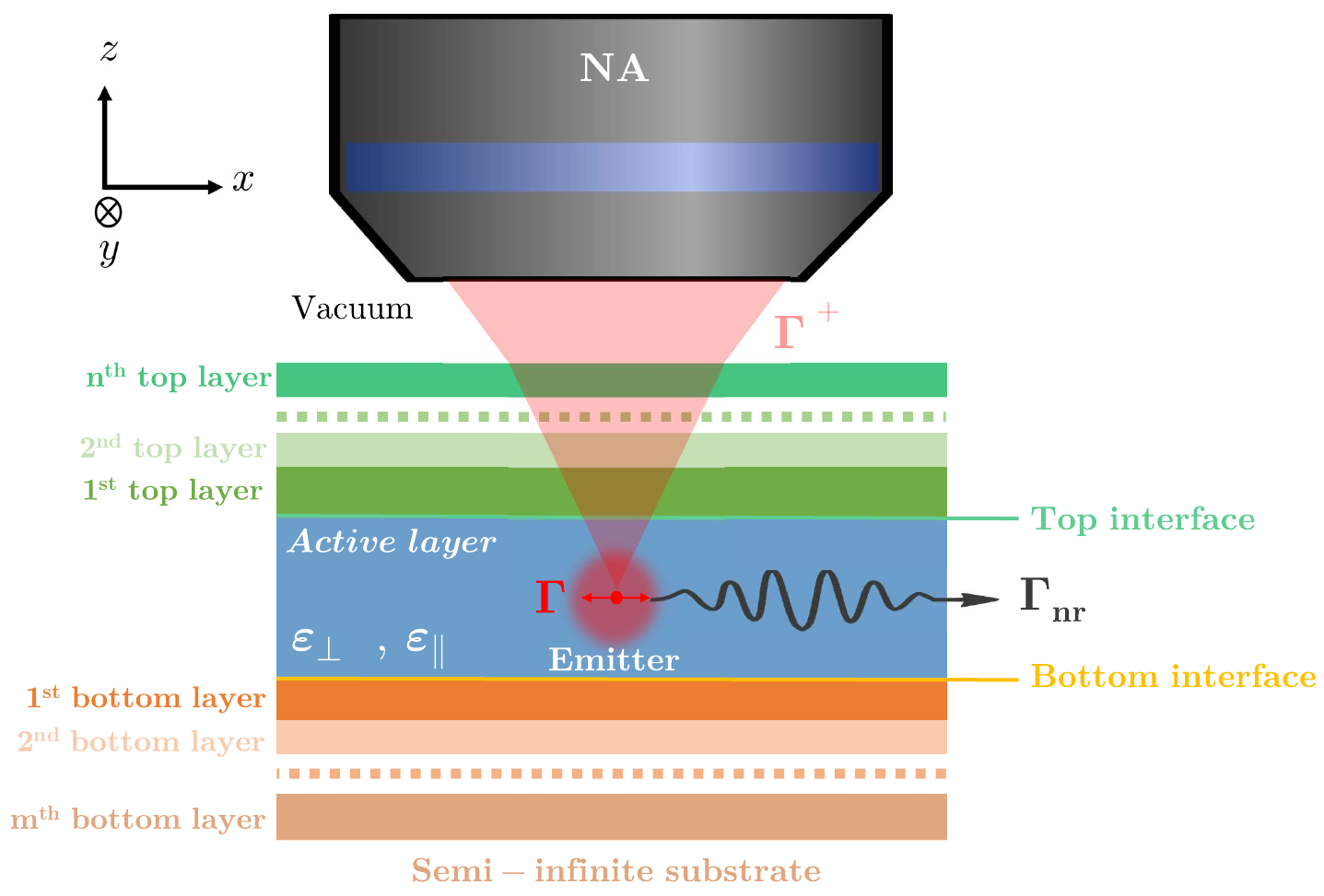}
	\caption{General sketch of the structure simulated in this work.}
	\label{Fig_sketch_general}
\end{figure}

Figure~\ref{Fig_sketch_general} illustrates the simulated system, which consists of a planar geometry with an infinite $xy$-plane and a vertical $z$-axis. A quantum emitter with dipole moment $\vect{d}$ is embedded in a host material within a vertical heterostructure. The host material is birefringent, characterized by its dielectric constants $\varepsilon_\perp \equiv \varepsilon_{xx} =\varepsilon_{yy}$ and $\varepsilon_\parallel \equiv \varepsilon_{zz}$. The host layer is sandwiched between top and bottom multilayer structures, with the media above the $n$-th top layer and below the $m$-th bottom layer being semi-infinite (corresponding to air or vacuum and substrate, respectively). Emitted light is collected from the top interface using a microscope objective (numerical aperture $\mathrm{NA}$) with its optical axis aligned along the $z$-direction.

We define $\Gamma_0^{\rm{hom}}$ as the radiative decay rate of the emitter in a hypothetical homogeneous host material of infinite thickness (i.e., without the multilayer structure). $\Gamma_0^{\rm{hom}}$ is an intrinsic parameter of the emitter. $\Gamma$ represents the total electromagnetic decay rate in the multilayer structure, including radiative decay into propagative modes in all directions and decay channels due to FRET towards neighboring absorbing layers. $\Gamma^+$ is the decay rate associated with the upward-collected light captured by the microscope objective. Finally, $\Gamma_{\rm{nr}}$ accounts for all other non-radiative decay channels unrelated to the optical dipole (e.g., relaxation toward dark states, charge transfer, etc.).

The PL intensity collected by the microscope objective is given by:
\begin{equation}
	\label{PLi}
	\mathrm{PL} \propto \mathscr{A} \times \frac{\Gamma^+}{\Gamma + \Gamma_{\rm{nr}}},
\end{equation}
where $\mathscr{A}$ is the absorption rate, proportional to both the emitter's optical absorption cross section and the magnitude of the Poynting vector of the electromagnetic field. Eq.~\eqref{PLi} whose microscopic derivation is given in Sec.~\ref{subsec:PL} describes the key parameters of our interest.

%% file: Sections/03-QE.tex
\section{Analytic Classical Electromagnetic model} \label{QEM}
In this section we outline the Analytic Classical Electromagnetic  model for calculating the electromagnetic-field-coupling induced decay rate of a point emitter in stratified dielectric environment that takes into account optical anisotropy of the media hosting the dipole-active centers. The calculation here employs CGS units for simplicity.

\subsection{General model}

\begin{figure}[h!]
	\includegraphics[width=\linewidth]{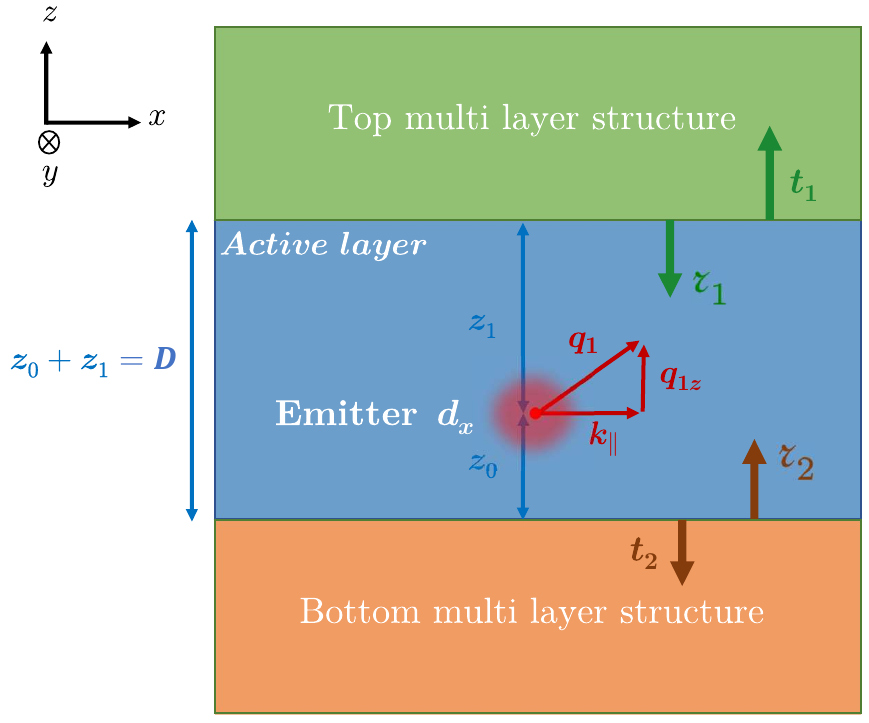}
	\caption{General sketch of the structure simulated with the ACE model.}
	\label{Fig_sketch_QE}
\end{figure}

We consider a point-like active center that produces dielectric polarization (dipole density) $\bm P = \bm {\mathcal P} \delta(\bm  r- \bm r_0)$ positioned at $\bm r_0$. Here $\bm{\mathcal P}$ is the quantum mechanical average of the center's dipole moment operator and $\delta(\bm r - \bm r_0)$ takes into account the fact that the typical size of the center's wavefunction ($\sim$\AA) is much smaller than all other length scales in the system including distances between the interfaces of the active media and radiation wavelength. The Cartesian components $\mathcal P_i$ ($i=x,y,z$) satisfy the equation of motion~\cite{fraunieNonradiativeEnergyTransfer2026,ivchenko225}
\begin{equation}
\label{dipole}
\mathrm i \frac{d\mathcal P_i}{dt} = (\omega_0 - \mathrm i \Gamma_{\rm nr}/2)\mathcal P_i - \frac{|{d_{i}}|^2}{\hbar}E_i(\bm r_0),
\end{equation}
where $\omega_0$ is the emission frequency, $d_{i}$ are the components of the effective transition-dipole matrix element, $E_i$ are the components of electric field at the position of the emitter and $\Gamma_{\rm nr}$ includes all losses unrelated to the coupling with electromagnetic field (non-radiative losses). Here we assume that the axes $x,y,z$ are eigenaxes for the center. The electric field at a frequency $\omega_0$ can be expressed via the polarization at the same frequency as~\cite{fraunieNonradiativeEnergyTransfer2026,ivchenko225,glazovPurcellFactorSmall2011} 
\begin{equation}
\label{field}
E_i(\bm r) = 4\pi \left(\frac{\omega_0}{c}\right)^2 \sum_{j} G_{ij}(\bm r, \bm r_0) \mathcal P_j,
\end{equation}
where we introduced the electromagnetic Green's function and neglected a minor difference between the bare emission frequency $\omega_0$ and the frequency renormalized by the light-matter interaction (Lamb shift). We stress that the Green's function takes into account all the effects of the medium.  Substituting Eq.~\eqref{field} into Eq.~\eqref{dipole} we obtain the decay rate of an electric dipole polarization caused by its coupling with electromagnetic field in the medium as~\cite{fraunieNonradiativeEnergyTransfer2026,ivchenko225,glazovPurcellFactorSmall2011,gomez-santosFluorescenceQuenchingGraphene2011}
\begin{equation}
\label{Gamma:0}
\Gamma = 8\pi \left(\frac{\omega_0}{c}\right)^2 \frac{|{d_{i}}|^2}{\hbar}\Im G_{ii}(\bm r_0,\bm r_0), \quad \tau = \frac{1}{\Gamma}.
\end{equation}
Note that the decay rate in Eq.~\eqref{Gamma:0} includes both the radiative decay rate into propagating modes of the field in the medium and the decay related to the absorption in the medium, including FRET, see Ref.~\cite{glazovPurcellFactorSmall2011} for details. 

Hence, it remains to build the Green's function for the system. We consider a point electric-dipole emitter inside an active layer (medium 1 in what follows, hBN for definiteness) of thickness $D$ (Fig.~\ref{Fig_sketch_QE}). The active layer medium is assumed to be uniaxial with the optical axis being normal to the interfaces and is chosen along $z$, so that the dielectric tensor writes:
\begin{equation}
 \hat\varepsilon_1=\begin{pmatrix}
 \epsp & 0& 0\\
 0 & \epsp & 0 \\
 0 & 0 &\epspa
 \end{pmatrix},
 \quad
 \epsp\equiv\varepsilon_{xx}=\varepsilon_{yy},
 \quad
 \epspa\equiv\varepsilon_{zz}.
 \label{eq:eps-tensor}
\end{equation}
The emitter is at a distance $z_0$ from the lower interface and $z_1=D-z_0$ from the upper interface (Fig.~\ref{Fig_sketch_QE}). The structure is translationally invariant in the $xy$ plane, hence the in-plane wave vector $\bm k_\parallel$ is conserved. We introduce $\kzero=\omega/c$ and $\kp=|\bm k_\parallel|$.

For a given $\kp$, the $s$-polarized wave in the active layer is ordinary and the $p$-polarized wave is extraordinary. Their out-of-plane wave-vector components are
\begin{subequations}
\label{eq:qz-aniso}
\begin{align}
 \qo&=\sqrt{\epsp\kzero^2-\kp^2},\\
 \qe&=\sqrt{\epsp\kzero^2-\frac{\epsp}{\epspa}\kp^2},
\end{align}
\end{subequations}
where the square root branches are chosen with $\Im q_z\geq0$. 

In what follows we need to introduce the transmission and reflection coefficients. For $s$ polarization we use the electric-field amplitude $E_s=E_y$. For $p$ polarization we write
\begin{equation}
 \bm E_p^{\pm}=E_p^{\pm}\,\bm e_p^{\pm},
 \qquad
 \bm e_p^{\pm}=\sqrt{\varepsilon_*}
 \left(
 \frac{\qe}{\epsp\kzero}\bm e_x
 \mp
 \frac{\kp}{\epspa\kzero}\bm e_z
 \right),
 \label{eq:p-basis}
\end{equation}
where $+$ ($-$) denotes propagation along $+z$ ($-z$), $\bm e_p^{\pm}$ is the unit vector of $p$-polarization, and
\begin{equation}
 \varepsilon_*=
 \frac{\kzero^2}
 { (\qe)^2/\epsp^2+\kp^2/\epspa^2 }.
 \label{eq:eps-star}
\end{equation}
For a propagating wave in a lossless active medium (e.g. hBN), $E_p$ is thus the amplitude of the full $p$-polarized electric field. Equation~\eqref{eq:p-basis} is also a convenient analytic continuation for evanescent waves. In the isotropic limit $\epsp=\epspa=\varepsilon$, one has $\varepsilon_*=\varepsilon$ and
\begin{equation}
 \bm e_p^{\pm}\to
 \frac{q_z}{\sqrt\varepsilon\kzero}\bm e_x
 \mp
 \frac{\kp}{\sqrt\varepsilon\kzero}\bm e_z,
\end{equation}
which is the usual $p$-polarization vector.

With these notations being introduced, let us consider a single interface between the active anisotropic medium 1 and an isotropic medium $j$ with dielectric constant $\varepsilon_j$,
\begin{equation}
\label{qjz}
 q_{jz}=\sqrt{\varepsilon_j\kzero^2-\kp^2}.
\end{equation}
With the convention~\eqref{eq:p-basis}, the Fresnel coefficients for incidence from medium 1 are
\begin{subequations}
\label{eq:fresnel-aniso-short}
\begin{align}
 r_{1j}^{s}&=\frac{\qo-q_{jz}}{\qo+q_{jz}},
 &
 t_{1j}^{s}&=1+r_{1j}^{s},
 \\[2mm]
 r_{1j}^{p}&=-\frac{\varepsilon_j\qe-\epsp q_{jz}}
 {\varepsilon_j\qe+\epsp q_{jz}},
 &
 t_{1j}^{p}&=\sqrt{\frac{\varepsilon_*}{\varepsilon_j}}\left(1-r_{1j}^{p}\right).
\end{align}
\end{subequations}
The extra sign in $r^p$ is introduced to have  $r^s=r^p$ at the normal incidence. The factors $({\varepsilon_*}/{\varepsilon_j})^{1/2}$ appear as a result of using $p$ wave amplitudes (rather than tangential components of the field). In the actual multilayer structure, all layers above and below the active layer slab are described by the effective reflection amplitudes $\mathscr r_1^\alpha$ and $\mathscr r_2^\alpha$ ($\alpha=s,p$) from the interfaces as ``seen'' by a wave inside the active layer. They can be obtained by the standard partial wave summation or transfer-matrix construction~\cite{sipeNewGreenfunctionFormalism1987,tomasGreenFunctionMultilayers1995} as presented in Sec.~\ref{subsec:r1r2}.

Finally, the diadic Green's function can be built using the approach of Refs.~\cite{demartiniSpontaneousEmissionOptical1991,novotnyPrinciplesNanoOptics2012,fangControlExcitonRadiative2019,koppensGraphenePlasmonicsPlatform2011,fraunieNonradiativeEnergyTransfer2026} in the form:
\begin{multline}
\hat G(\mathbf r_0,\mathbf r_0)
=
\frac{\mathrm i}{8\pi}\int_0^\infty dk_\parallel\,k_\parallel \\
\times
\Bigg\{
\left[
\frac{\mathscr E_s}{q_z^o}
+
\frac{\mathscr E_p}{q_z^e}
\left(1-\frac{k_\parallel^2}
{\varepsilon_\parallel k_0^2}\right)
\right]
(\mathbf e_x\mathbf e_x+\mathbf e_y\mathbf e_y)
\\
+
\frac{2\varepsilon_\perp k_\parallel^2}
{k_0^2\varepsilon_\parallel^2q_z^e}
\mathscr E_p^{(z)}
\,\mathbf e_z\mathbf e_z
\Bigg\}.
\end{multline}
The factors $\mathscr E_\alpha$ describe the field enhancement at the position of the dipole due to reflections from the boundaries of the medium 1. They are specified below in Sec.~\ref{subsec:enh}. For a dipole in an unbounded anisotropic medium we have $\mathscr E_\alpha\equiv 1$ ($\alpha=s,p$).

As a result for the electromagnetic decay rate introduced in Eq.~\eqref{Gamma:0}, we have:
\begin{multline}
\label{rad:aniso}
\Gamma = k_0^2\frac{|d_x|^2}{\hbar}\int_0^\infty d k_\parallel k_\parallel \Re{\left\{\frac{1}{q_z^o} \mathscr E_s + \frac{1}{q_{z}^e}\left(1-\frac{k_\parallel^2}{k_0^2\varepsilon_\parallel}\right)\mathscr E_p \right\}}\\
+ k_0^2\frac{|d_z|^2}{\hbar} \int_0^\infty d k_\parallel k_\parallel \Re\left\{\frac{2\varepsilon_\perp}{q_{z}^e}\frac{k^2_\parallel}{k_0^2\varepsilon_\parallel^2}\mathscr E_p^{(z)} \right\},
\end{multline}
Here $\bm d$ is the transition dipole. The first line $\propto |d_x|^2$ corresponds to the in-plane oriented transition dipole and the second line describes the $z$-oriented transition dipole contribution.

For emission into homogeneous hBN of the in-plane dipole we have  the ordinary 
\begin{subequations}
\label{aniso:hBN:Gamma0}
\begin{equation}
\label{aniso:hBN:Gamma0:o}
\Gamma_{\rm hBN}^{\rm o} = \left(\frac{\omega}{c}\right)^3 \frac{|d_x|^2}{\hbar} \sqrt{\varepsilon_\perp},
\end{equation}
and extraordinary 
\begin{equation}
\label{aniso:hBN:Gamma0:e}
\Gamma_{\rm hBN}^{\rm e} = \frac{1}{3} \left(\frac{\omega}{c}\right)^3 \frac{|d_x|^2}{\hbar}\frac{\varepsilon_\parallel}{\sqrt{\varepsilon_\perp}},
\end{equation}
waves contribution, with the total radiative decay rate
\begin{equation}
\label{aniso:hBN:Gamma0:tot}
\Gamma_{\rm hBN}^{\rm aniso,tot} \equiv \Gamma_0^{\rm hom}= \frac{4}{3} \left(\frac{\omega}{c}\right)^3 \frac{|d_x|^2}{\hbar}\frac{\varepsilon_\parallel + 3\varepsilon_\perp}{4\sqrt{\varepsilon_\perp}}.
\end{equation}
in agreement with Eq. (30) of~\cite{messingerSpontaneousEmissionAnisotropic2020}, see also Ref.~\cite{alekseevAtomicRadiationAnisotropic1965}.
\end{subequations}

\subsection{Enhancement factors}\label{subsec:enh}

The in-plane polarized point dipole source emits the waves of the same amplitude in both $z \to + \infty$ and $z\to -\infty$ directions. Therefore the partial-wave summation in derivation of enhancement factors is the same as in the isotropic problem~\cite{fraunieNonradiativeEnergyTransfer2026,sipeNewGreenfunctionFormalism1987}. Defining
\begin{equation}
\label{qsqp}
 q_s=\qo,
 \qquad
 q_p=\qe,
\end{equation}
we obtain the field enhancement at the emitter position
\begin{equation}
\label{eq:Enhancement-short}
 \mathscr{E}_\alpha=
 \frac{\left(1+\mathscr{r}_2^\alpha e^{2\mathrm i q_\alpha z_0}\right)
       \left(1+\mathscr r_1^\alpha e^{2\mathrm i q_\alpha z_1}\right)}
      {1-\mathscr{r}_1^\alpha \mathscr{r}_2^\alpha e^{2\mathrm i q_\alpha D}},
 \qquad \alpha=s,p.
\end{equation}

For the following we also need the  enhancement factor for the field transmitted through the upper interface (the structure above media 1) which is obtained from the same partial-wave summation. Following Ref.~\cite{fraunieNonradiativeEnergyTransfer2026} we define the enhancement for the squared absolute value of the field as
\begin{equation}
\label{eq:Upward-short}
 \mathscr{U}_\alpha=
 \left|
 \mathscr{t}_1^\alpha
 \frac{e^{\mathrm i q_\alpha z_1}
       +\mathscr{r}_2^\alpha e^{\mathrm i q_\alpha(D+z_0)}}
      {1-\mathscr{r}_1^\alpha \mathscr{r}_2^\alpha e^{2\mathrm i q_\alpha D}}
 \right|^2,
 \qquad \alpha=s,p.
\end{equation}
Here the transmission coefficients $\mathscr t_1^\alpha$ are the amplitude transmission coefficients through the upper interface. Note that this expression takes into account both multiple passages of the field between the hBN interfaces and the fact that the transmitted wave is a sum of the directly transmitted wave and the wave reflected from the bottom interface.

Note that since $(e_p^+)_z = -(e_p^-)_z$, for $z$-polarized dipole the sign of the reflected wave should be inverted in evaluation of the enhancement factors with the result
\begin{subequations}
\begin{equation}
\label{eq:Enhancement-short:z}
 \mathscr E_\alpha^{(z)}=
 \frac{\left(1-\mathscr r_2^\alpha e^{2\mathrm i q_\alpha z_0}\right)
       \left(1-\mathscr r_1^\alpha e^{2\mathrm i q_\alpha z_1}\right)}
      {1-\mathscr r_1^\alpha \mathscr r_2^\alpha e^{2\mathrm i q_\alpha D}},
\end{equation}
\begin{equation}
\label{eq:Upward-short:z}
 \mathscr U_\alpha^{(z)}=
 \left|
 \mathscr t_1^\alpha
 \frac{e^{\mathrm i q_\alpha z_1}
       -\mathscr r_2^\alpha e^{\mathrm i q_\alpha(D+z_0)}}
      {1-\mathscr r_1^\alpha \mathscr r_2^\alpha e^{2\mathrm i q_\alpha D}}
 \right|^2.
\end{equation}
\end{subequations}
The following discussion mainly focuses on the in-plane polarized dipole and Eqs.~\eqref{eq:Enhancement-short} and \eqref{eq:Upward-short} are used unless otherwise stated.

%\subsection{Total rate $\Gamma$}

\subsection{Collected rate $\Gamma^+$}

We now consider photons leaving in air or vacuum (labeled as medium $0$) through the upper interface and collected by an objective of numerical aperture ${\rm NA}$. For the collected modes
\begin{equation}
 0\leq\kp\leq \kzero {\rm NA},
 \qquad
 \qoz=\sqrt{\kzero^2-\kp^2}.
 \label{eq:collection-cone}
\end{equation}
The quantities $\qo$, $\qe$, and $\qoz$ are then real for the experimentally relevant dielectric hBN provided $\varepsilon_\perp, \varepsilon_\parallel >1$.

The squared amplitudes $\mathscr U_s$ and $\mathscr U_p$ in Eq.~\eqref{eq:Upward-short} must be converted to transmitted energy fluxes. For $s$ polarization the flux ratio is
\begin{equation}
 F_s=\frac{\qoz}{\qo}.
 \label{eq:Fs-short}
\end{equation}
For the extraordinary $p$ wave and in the absence of losses in hBN, the $z$ component of the Poynting vector $S_z^{(p)}$ is:
\begin{equation}
 S_z^{(p)}=\frac{c}{2\pi}
 \frac{\varepsilon_*\qe}{\epsp\kzero}|E_p|^2,
\end{equation}
whereas in air
\begin{equation}
 S_{z,0}^{(p)}=\frac{c}{2\pi}\frac{\qoz}{\kzero}|E_{p,0}|^2.
\label{S:air}
\end{equation}
Hence the flux-conversion factor is obtained by multiplying $S_z^{(p)}$ with $|t_1^p|^2$:
\begin{equation}
\label{eq:Fp-short}
 F_p=
 \frac{\qoz}{\qe}
 \frac{\epspa^2(\qe)^2+\epsp^2\kp^2}
 {\kzero^2\epsp\epspa^2}.
\end{equation}
Equivalently, $F_p=\epsp\qoz/(\varepsilon_*\qe)$. The single-interface energy-conservation relation therefore reads
\begin{equation}
 |r_{10}^\alpha|^2+F_\alpha|t_{10}^\alpha|^2=1, \quad \alpha = s,p.
 \label{eq:flux-conservation-short}
\end{equation}

The `collected' decay rate is therefore
\begin{multline}
\label{eq:Gamma-plus-short}
 \Gamma^+=\frac{1}{2}\kzero^2\frac{|d_x|^2}{\hbar}
 \int_0^{\kzero {\rm NA}}d\kp\,\kp \\
 \times
 \left\{
 \frac{F_s\mathscr U_s}{\qo}
 +\frac{F_p\mathscr U_p}{\qe}
 \left(1-\frac{\kp^2}{\epspa\kzero^2}\right)
 \right\}.
\end{multline}
The factor $1/2$ reflects the equal emission into the positive and negative $z$ directions before the interfaces are introduced. For the collection cone all flux factors are real.

\subsection{Effective Fresnel coefficients $\mathscr{r}_1$, $\mathscr{t}_1$ and $\mathscr{r}_2$}\label{subsec:r1r2}
The transfer matrix formalism is used to calculate the effective Fresnel coefficients $\mathscr r_1$, $\mathscr r_2$ and $\mathscr{t}_1$ introduced above.

The transfer matrix for an interface between layers $i$ and $i+1$ is written as:
\begin{equation}
	\label{Tr_matrix_i_i+1}
	\hat{T}_{i,i+1}^{\beta} = \frac{1}{t_{i+1,i}^{\beta}}
	\begin{pmatrix}
		t_{i,i+1}^{\beta}t_{i+1,i}^{\beta}-r_{i,i+1}^{\beta}r_{i+1,i}^{\beta} & r_{i+1,i}^{\beta} \\
		-r_{i,i+1}^{\beta} & 1 
	\end{pmatrix}
\end{equation}
where $r_{i,i+1}$ and $t_{i,i+1}$ are the Fresnel coefficients at the interface between layers $i$ and $i+1$ and $\beta=s,p$ denotes, as before, the polarization of light.

%%%%%%%%%%%%%%%%%%%%%%%%%%%%%%%%%%%%%%%%%%%%%%%%%%%%%%%%%%%%%%%%%%%%%%%%%%%%%%%%%%%%%%%%%%%%%%%%%%%%%%%%%%%%%%%%%%%%%%%%%%%%%%%%%

Let media $i$ and $j$ be uniaxial, with optical axes along $z$, and define
\begin{align}
q_{i,o}&=\sqrt{\varepsilon_{i\perp}\kzero^2-\kp^2},\\
q_{i,e}&=\sqrt{\varepsilon_{i\perp}\kzero^2-
\frac{\varepsilon_{i\perp}}{\varepsilon_{i\parallel}}\kp^2},\\
\varepsilon_i^*&=\frac{\kzero^2}
{q_{i,e}^2/\varepsilon_{i\perp}^2+\kp^2/\varepsilon_{i\parallel}^2}.
\end{align}
Then
\begin{subequations}
\label{eq:fresnel-aniso-short:full}
\begin{align}
r_{ij}^s=\frac{q_{i,o}-q_{j,o}}{q_{i,o}+q_{j,o}},
&\qquad
t_{ij}^s=1+r_{ij}^s,\\[1mm]
r_{ij}^p=-
\frac{\varepsilon_{j\perp}q_{i,e}-\varepsilon_{i\perp}q_{j,e}}
     {\varepsilon_{j\perp}q_{i,e}+\varepsilon_{i\perp}q_{j,e}},
&\qquad
t_{ij}^p=\sqrt{\frac{\varepsilon_i^*}{\varepsilon_j^*}}
\left(1-r_{ij}^p\right).
\end{align}
\end{subequations}
Naturally, $r_{ji}^{s,p}=-r_{ij}^{s,p}$, $t_{ji}^{s}=1+r_{ji}^{s}$, and $t_{ji}^{p}=\sqrt{\frac{\varepsilon_j^*}{\varepsilon_i^*}}
\left(1-r_{ji}^{p}\right)$. In the case where one of the media is isotropic these expressions reduce to Eq.~\eqref{eq:fresnel-aniso-short}.

The transfer matrix for a homogeneous layer $i$ of thickness $L_i$ is written as:
\begin{equation}
	\label{Tr_matrix_i}
	\hat{T}_{i}^{\beta} =
	\begin{pmatrix}
		\exp  \left(\mathrm i q_{i,\beta} L_i \right) & 0 \\
		0 & \exp  \left(-\mathrm i q_{i,\beta} L_i \right) 
	\end{pmatrix}
\end{equation}
where $\beta$ stands for $s\equiv o$ and $p\equiv e$.

%%%%%%%%%%%%%%%%%%%%%%%%%%%%%%%%%%%%%%%%%%%%%%%%%%%%%%%%%%%%%%%%%%%%%%%%%%%%%%%%%%%%%%%%%%%%%%%%%%%%%%%%%%%%%%%%%%%%%%%%%%%%%%%%%
For a strictly 2D layer, it is useful to define its Fresnel coefficients from the optical conductivity rather than from a dielectric permittivity and a thickness. For instance, the transmission and reflection coefficients of a monolayer graphene in vacuum are defined in CGS unit format as: 
\begin{equation}
	\label{tgr}
	t^{s}_{gr}= \frac{1}{1+ \frac{2\pi\sigma}{c} \frac{k_{0}}{q_{0z}}} , \quad t^{p}_{gr}= \frac{1}{1+ \frac{2\pi\sigma}{c} \frac{q_{0z}}{k_{0}}}
\end{equation}
\begin{equation}
	\label{rgr}
	r_{gr}^{s} = t^{s}_{gr} - 1 , \quad r_{gr}^{p} = t^{p}_{gr} - 1\addMisha{,}
\end{equation}
where $\sigma$ is the sheet conductivity of graphene.

The corresponding transfer matrix for a monolayer graphene in vacuum is: 
\begin{equation}
	\label{tr:graphene}
	\hat{T}_{gr,vac}^\beta = \frac{1}{t_{gr}^\beta}\begin{pmatrix}
			(t_{gr}^\beta)^2 - (r_{gr}^\beta)^2 & r_{gr}^\beta\\
			-r_{gr}^\beta & 1
		\end{pmatrix}\addMisha{.}
\end{equation}

Finally, the total transfer matrix for a multilayer structure from layer 1 to layer $n$ is given by the ordered product:
\begin{equation}
	\label{Tr_matrix_tot}
	\hat{T}_{\mathrm{tot}}^{\beta} = \hat{T}_{n-1,n}^{\beta}\hat{T}_{n-1}^{\beta}...\hat{T}_{2,3}^{\beta}\hat{T}_{2}^{\beta}\hat{T}_{1,2}^{\beta} 
	=  \left(\prod_{i=2}^{n-1}{\hat{T}_{i,i+1}^{\beta}\hat{T}_{i}^{\beta}}\right)\hat{T}_{1,2}^{\beta}.
\end{equation}

If a graphene layer is embedded in the multilayer structure (for instance in hBN), the transfer matrix of Eq.~\eqref{tr:graphene} must be wrapped using:
\begin{equation}
	\label{tr:graphene_hBN}
	\hat{T}_{gr,hBN}^\beta =\hat{T}_{hBN,vac}\hat{T}_{gr,vac}^\beta\hat{T}_{vac,hBN}
\end{equation}

Ultimately, the coefficients $\mathscr{r}^{\beta}$ and $\mathscr{t}^{\beta}$ are calculated using:
\begin{equation}
	\label{effective_Fresnel}
	\mathscr{r}^{\beta} = -\frac{\hat{T}_{\mathrm{tot}}^{\beta}\left(2,1 \right)}{\hat{T}_{\mathrm{tot}}^{\beta}\left(2,2 \right)}
\end{equation}
\[
\mathscr{t}^{\beta} = \hat{T}_{\mathrm{tot}}^{\beta}\left(1,1 \right)-\frac{\hat{T}_{\mathrm{tot}}^{\beta}\left(2,1 \right)\hat{T}_{\mathrm{tot}}^{\beta}\left(1,2 \right)}{\hat{T}_{\mathrm{tot}}^{\beta}\left(2,2 \right)}
\]

\subsection{Calculation of absorption}\label{subsec:abs}
As shown by Eq.\ref{PLi}, we also need to calculate the absorption.
We consider excitation of a point emitter located at $\bm r_0$ in the
	anisotropic active layer. In the weak-excitation regime, the absorption rate
	is proportional to the absolute value squared of the local electric field scalar product with the transition  dipole,
	\begin{equation}
		W_{\rm abs}\propto
		\left|\bm d\cdot \bm E_{\rm loc}(\bm r_0)\right|^2.
	\end{equation}
	For a plane-wave component with in-plane wave vector $k_\parallel$, let us define
	the local excitation factors 
	\begin{equation}
		\mathscr L_\alpha(k_\parallel)
		=
		\bar{\mathscr t}_1^\alpha
		\frac{
			e^{\mathrm i q_\alpha z_1}
			+
			\mathscr r_2^\alpha
			e^{\mathrm i q_\alpha(D+z_0)}
		}{
			1-\mathscr r_1^\alpha\mathscr r_2^\alpha
			e^{2\mathrm i q_\alpha D}
		},
		\qquad
		\alpha=s,p,
		\label{eq:Lalpha}
	\end{equation}
	where $q_\alpha$ are defined in Eq.~\eqref{qsqp}, and $\bar{\mathscr t}_1^\alpha$ is the transmission amplitude through the
	upper multilayer for incidence from vacuum into the active layer, cf. Eq.~\eqref{eq:Upward-short}. For our structure  $\bar{\mathscr t}_1^\alpha$ are related to the transmission amplitude coefficients
	$\mathscr t_1^\alpha$ used for emission from the active layer into vacuum by
	\begin{equation}
		\bar{\mathscr t}_1^\alpha
		=
		F_\alpha\,\mathscr t_1^\alpha,
		\label{eq:treverse}
	\end{equation}
	with the factors $F_\alpha$ given by Eqs.~\eqref{eq:Fs-short} and \eqref{eq:Fp-short}.

For a linearly polarized beam with polarization parallel to an in-plane
	transition dipole, the electric field at the emitter can be written, up to an
	overall normalization factor, as
	\begin{equation}
		E_{\parallel}^{\rm loc}
		\propto
		\int_0^{k_0{\rm NA}}
		dk_\parallel\,k_\parallel\,\mathcal I(k_\parallel)
		\left[
		\mathscr L_s(k_\parallel)
		+
		\xi_p(k_\parallel)\mathscr L_p(k_\parallel)
		\right],
		\label{eq:Eloc-k}
	\end{equation}
	where $\mathcal I(k_\parallel)$ describes the illumination of the objective pupil and $\xi_p$ is defined by
	
	\begin{equation}
		\label{eq:xi}
		\xi_p
		=
		\frac{\sqrt{\varepsilon_*}\,q_z^e}
		{\varepsilon_\perp k_0}
	\end{equation}
	
Finally, the absorption is defined as:
\begin{equation}
	\label{eq:Aabs}
	 \mathscr{A} \propto \left|E_{\parallel}^{\rm loc}\right|^2.
\end{equation}

%It is  natural to define an absorption enhancement relative to the same
%	focused beam in vacuum as
%	\begin{equation}
%		\mathscr A_{\rm abs}
%		=
%		\left|
%		\frac{
%			\displaystyle
%			\int_0^{k_0{\rm NA}}
%			dk_\parallel\,k_\parallel\,\mathcal I(k_\parallel)
%			\left[
%			\mathscr L_s+
%			\xi_p\mathscr L_p
%			\right]
%		}{
%			\displaystyle
%			\int_0^{k_0{\rm NA}}
%			dk_\parallel\,k_\parallel\,\mathcal I(k_\parallel)
%			\left[
%			1+\frac{q_{0z}}{k_0}
%			\right]
%		}
%		\right|^2 .
%		\label{eq:Aabs-k}
%	\end{equation}
%	Indeed, in vacuum we have
%	$\mathscr L_s=\mathscr L_p=1$ and
%	$\xi_p=q_{0z}/k_0$.

\subsection{Photoluminescence from microscopic approach}\label{subsec:PL}

To calculate the PL intensity we use the random sources approach previously successfully applied to a number of semiconductor systems~\cite{deychExcitonLuminescenceOnedimensional2007,averkievCollectiveModesQuantum2009}. To that end we supplement Eq.~\eqref{dipole} by random Langevin source \(\xi_i(t)\) that describes incoherent fluctuations of the emitter polarization generated by optical pumping and subsequent relaxation into the emitting state:
\begin{equation}
\mathrm{i}\frac{d\mathcal P_i}{dt}
=
\left(\omega_0-\mathrm{i}\Gamma_{\rm nr}/2\right)\mathcal P_i
-\frac{|d_i|^2}{\hbar}E_i(\bm r_0)
+\xi_i(t).
\label{eq:dipole-Langevin}
\end{equation}
Using Eq.~\eqref{field} and including the renormalization of the transition frequency into $\omega_0$ the dipole response can be written as
\begin{equation}
\mathcal P_{i,\omega}
=
\frac{\xi_{i,\omega}}
{\omega-\omega_0
+\mathrm{i}\Gamma_{\rm tot}/2},
\qquad
\Gamma_{\rm tot}=\Gamma+\Gamma_{\rm nr}.
\label{eq:Pomega}
\end{equation}

The electric field detected in the upper half-space [$\bm r = (\bm \rho, z)$, $z>0$] is
\begin{equation}
E_\mu(\bm r,\omega)
=
4\pi k_0^2
G_{\mu i}(\bm r,\bm r_0;\omega)
\frac{\xi_{i,\omega}}
{\omega-\omega_0
+\mathrm{i}\Gamma_{\rm tot}/2} .
\label{eq:E-det}
\end{equation}
We decompose the outgoing field into plane-wave modes,
\begin{equation}
\bm E^+(\bm \rho,z,\omega)
=
\sum_{\alpha=s,p}
\int\frac{d^2k_\parallel}{(2\pi)^2}\,
E_\alpha^+(\bm k_\parallel,\omega)\,
\bm e_\alpha^+\,
e^{\mathrm{i}\bm k_\parallel\cdot\bm\rho
+\mathrm{i}q_{0z}z},
\label{eq:plane-wave-decomp}
\end{equation}
with $\bm e_\alpha^+$ being the basis vectors for corresponding polarization in vacuum [cf. Eq.~\eqref{eq:p-basis}] and $q_{0z}$ defined by Eq.~\eqref{qjz} with $\varepsilon_j=1$.
In accordance with Eq.~\eqref{eq:E-det} For a source dipole $\bm{\mathcal P}$,
\begin{equation}
E_\alpha^+(\bm k_\parallel,\omega)
=
4\pi k_0^2\,
\mathcal G_{\alpha i}^+
(\bm k_\parallel,\omega)\,
\mathcal P_{i,\omega},
\label{eq:Gmode}
\end{equation}
where $\mathcal G_{\alpha i}^+$ is the projection of the diadic Green's function
onto the outgoing mode $(\bm k_\parallel,\alpha)$.

For our electric-field amplitude definition, the $z$-directed Poynting flux
of one propagating vacuum mode is [cf Eq. \eqref{S:air}]
\begin{equation}
S_z
=
\frac{c}{2\pi}
\frac{q_{0z}}{k_0}
|E_\alpha|^2 .
\label{eq:Poynting-mode}
\end{equation}
Taking into account orthogonality of different $\bm k_\parallel$ components we obtain for the power collected by
an objective with numerical aperture ${\rm NA}$
\begin{multline}
P_i^+(\omega)
=
\frac{c}{2\pi}
(4\pi k_0^2)^2
|\mathcal P_{i,\omega}|^2
\\
\times
\sum_{\alpha=s,p}
\int_{k_\parallel<k_0{\rm NA}}
\frac{d^2k_\parallel}{(2\pi)^2}
\frac{q_{0z}}{k_0}
\left|
\mathcal G_{\alpha i}^+
(\bm k_\parallel,\omega)
\right|^2 .
\label{eq:Pplus-mode-sum}
\end{multline}

The sum in Eq.~\eqref{eq:Pplus-mode-sum} can be evaluated using explicit expressions for the Green's function. 
 We consider $x$-polarized dipole emitter and write
\begin{equation}
\bm{k}_{\parallel}
=
k_{\parallel}
\left(
\cos\varphi\,\bm{e}_x
+
\sin\varphi\,\bm{e}_y
\right),
\end{equation}
and introduce
\begin{equation}
\label{eq:xip}
\xi_p
=
\frac{\sqrt{\varepsilon_*}\,q_z^e}
{\varepsilon_\perp k_0},
\qquad
B_p
=
1-
\frac{k_{\parallel}^2}
{\varepsilon_\parallel k_0^2}.
\end{equation}

For an $x$-oriented dipole, the upward-propagating part of the
mode-resolved Green tensor in the active layer is
\begin{equation}
\hat G^{(0)+}(\bm{k}_{\parallel})\bm{e}_x
=
-\frac{\mathrm{i}\sin\varphi}{2q_z^o}
\,\bm{e}_s
+
\frac{\mathrm{i}\cos\varphi}{2q_z^e}
\frac{B_p}{\xi_p}
\,\bm{e}_p^+ .
\end{equation}

The multilayer structure modifies the upward amplitudes according to
\begin{equation}
\mathscr{T}_{\alpha}^{+}
=
\mathscr{t}_1^\alpha
\frac{
e^{\mathrm{i}q_\alpha z_1}
+
\mathscr{r}_2^\alpha
e^{\mathrm{i}q_\alpha(D+z_0)}
}{
1-
\mathscr{r}_1^\alpha
\mathscr{r}_2^\alpha
e^{2\mathrm{i}q_\alpha D}
},
\end{equation}
and, as one can readily see, $\mathscr{U}_\alpha
= \left|\mathscr{T}_{\alpha}^{+}\right|^2$ [cf. Eq.~\eqref{eq:Upward-short}].

The Green-function components of the outgoing vacuum modes are therefore
\begin{subequations}
\begin{align}
\mathcal{G}_{sx}^{+}
&=
-\frac{\mathrm{i}\sin\varphi}{2q_z^o}
\mathscr{T}_s^{+},
\\
\mathcal{G}_{px}^{+}
&=
\frac{\mathrm{i}\cos\varphi}{2q_z^e}
\frac{B_p}{\xi_p}
\mathscr{T}_p^{+} \equiv 
\frac{\mathrm{i}\cos\varphi}
{2\sqrt{\varepsilon_*}\,k_0}
\mathscr{T}_p^{+}.
\end{align}
\end{subequations}
Substituting these expressions into Eq.~\eqref{eq:Pplus-mode-sum}, performing integrations and making use of the identity
\[
\frac{q_{0z}}{\varepsilon_*}
=
k_0^2
\frac{F_p}{q_z^e}
\left(
1-
\frac{k_{\parallel}^2}
{\varepsilon_\parallel k_0^2}
\right)
\]
we finally obtain 
\begin{equation}
P_x^+
=
\hbar\omega\,\Gamma^+
\frac{|\mathcal{P}_x|^2}{|d_x|^2},
\label{eq:Pplus-Gamma}.
\end{equation}
with $\Gamma^+$ being given by Eq.~\eqref{eq:Gamma-plus-short}

What remains is to evaluate the emission spectrum. We assume stationary white Langevin noise given by the correlation function [$\xi_i(t) = (2\pi)^{-1} \int d\omega \xi_{i,\omega}e^{-\mathrm{i}\omega t}$]
\begin{equation}
\left\langle
\xi_{i,\omega}\xi_{j,\omega'}^*
\right\rangle
=
2\pi S_i\,
\delta_{ij}\delta(\omega-\omega').
\label{eq:noise-correlator}
\end{equation}
and obtain from Eq.~\eqref{eq:Pomega} 
\begin{equation}
\left\langle
\mathcal P_{i,\omega}
\mathcal P_{j,\omega'}^*
\right\rangle
=
2\pi\delta_{ij}\delta(\omega-\omega')
\frac{S_i}
{
(\omega-\omega_0)^2+
\Gamma_{\rm tot}^2/4
}.
\label{eq:P-correlator}
\end{equation}
Here the parameter $S_i$ determines the excitation rate. In the weak-excitation regime the Langevin-noise strength is proportional to
the excitation rate,
\begin{equation}
S_i\propto W_{\rm exc}\propto\mathscr A,
\end{equation}
where $\mathscr A$ includes the absorption cross section and the local-field
enhancement for excitation through the finite-NA objective, see Sec.~\ref{subsec:abs}.
Hence, we obtain from  Eq.~\eqref{eq:Pplus-Gamma} the spectral power collected by the
objective in the form
\begin{equation}
I_i^+(\omega)
=
\frac{2\hbar\omega}{|d_i|^2}
\Gamma_i^+(\omega)
\frac{
S_i
}{
(\omega-\omega_0)^2+
\Gamma_{\rm tot}^2/4
}.
\label{eq:Iplus-spectrum}
\end{equation}
Integrating over the frequency and assuming that $\Gamma_{\rm tot}$ is much smaller than frequency spread of random sources and taking into account that for the other factors $\omega$ can be set to $\omega_0$ we have
\begin{equation}
P_{\rm PL}^+
=
\int\frac{d\omega}{2\pi}\,
I_i^+(\omega),
\end{equation}
we obtain
\begin{equation}
P_{\rm PL}^+
=
\frac{\hbar\omega_0}{|d_i|^2}
S_i
\frac{
\Gamma_i^+
}{
\Gamma_i+\Gamma_{\rm nr}
} \propto \mathcal A \frac{
\Gamma_i^+
}{
\Gamma_i+\Gamma_{\rm nr}
},
\label{eq:PL-Langevin}
\end{equation}
in full agreement with Eq.~\eqref{PLi}.

\subsection{Summary}
 We summarize in this section the strategy and the useful equations to calculate the PL of an emitter.
 \begin{itemize}
 	\item Calculate the Fresnel coefficients of each interface using Eq.~\eqref{eq:fresnel-aniso-short:full}.
 	\item Calculate the transfer matrices related to both the stratified structure above and below the active medium using Eq.~\eqref{Tr_matrix_i_i+1},\eqref{Tr_matrix_i},\eqref{Tr_matrix_tot} and the corresponding effective Fresnel coefficients $\mathscr{r}_1$, $\mathscr{t}_1$ and $\mathscr{r}_2$ using Eq.~\eqref{effective_Fresnel}.
 	\item Calculate the enhancement factors $\mathscr{E}_\alpha$, $\mathscr{U}_\alpha$ and $\mathscr{L}_\alpha$ using Eq.~\eqref{eq:Enhancement-short},\eqref{eq:Upward-short},\eqref{eq:Lalpha}.
 	\item Calculate $\mathscr{A}$ using Eq.~\eqref{eq:Eloc-k},\eqref{eq:Aabs}, $\Gamma^+$ using Eq.~\eqref{eq:Gamma-plus-short} and $\Gamma$ using Eq.~\eqref{rad:aniso}. Note that $\Gamma^+$ and $\Gamma$ are usually normalized with respect to $\Gamma_0^{\rm hom}$ using Eq.~\eqref{aniso:hBN:Gamma0:tot}.
 	\item Calculate the PL using Eq.~\eqref{PLi}.
 	
 \end{itemize}

%% file: Sections/04-FDTD.tex
\section{Finite Difference Time Domain approach} \label{FDTD}
In this work, we benchmark the results of our ACE modeling with respect to finite difference time domain (FDTD) simulations, owing to the robustness, versatility and accuracy that are warranted by this mature modeling tool \cite{taflove_computational_2005}. All FDTD simulations have been performed using the FULLWAVE commercial solver included in the RSOFT simulation package [\href{https://www.keysight.com}{https://www.keysight.com}].  Simulations are run on a computer comprising 32 CPU cores operating at 3.1 GHz clockrate.

The application of FDTD to the study of spontaneous emission in structured photonic environments is rooted in the quantum-classical analogy introduced in Sec.~\ref{simulated_structure}. A quantum emitter, such as an atom, a point defect, a molecule or a quantum dot, is modeled as a point dipole source, placed in a dielectric medium of refractive index $n$. The dipole is continuously driven starting at time $t=0$, and the total power it would radiate in an infinite homogeneous medium with index $n$, $P_{\mathrm{hom}}$, is used as a reference. Maxwell’s equations are solved in the time domain. After some transient regime, the electromagnetic field reaches a stationary behavior. The total electromagnetic power $P_{\mathrm{M}}$ that is generated by the emitter is estimated by calculating the flux of the Poynting vector through a parallepipedic surface (a ``power monitor'') that surrounds the emitter. The ratio
 \[
 \frac{P_{\mathrm{M}}}{P_{\mathrm{hom}}}=\frac{\Gamma}{\Gamma_0^{\rm hom}}
 \]
 estimates the magnitude of the enhancement/inhibition of emitter’s relaxation due to the modification of its electromagnetic environment. By construction, FDTD captures accurately the Purcell effect in optical microcavities \cite{hwang_spontaneous_1999,xu_finite-difference_2000}, spontaneous emission inhibition in photonic crystals \cite{noda_spontaneous-emission_2007} and photonic wires \cite{cadeddu_fiber-coupled_2016} as well as accelerated relaxation due to FRET, when the emitter is located near an absorbing medium such as plasmonic resonators \cite{gong_design_2007}.
 
 In our calculation, we also use a rectangular power monitor, placed above the top surface of the heterostructure, to measure the total radiated power towards air, $P^{+}$.  We obtain $\Gamma^{+}$ from : 
 \[
 \frac{P^{+}}{P_{\mathrm{hom}}}=\frac{\Gamma^{+}}{\Gamma_0^{\rm hom}}
 \]

\begin{figure}[h]
	\includegraphics[width=\linewidth]{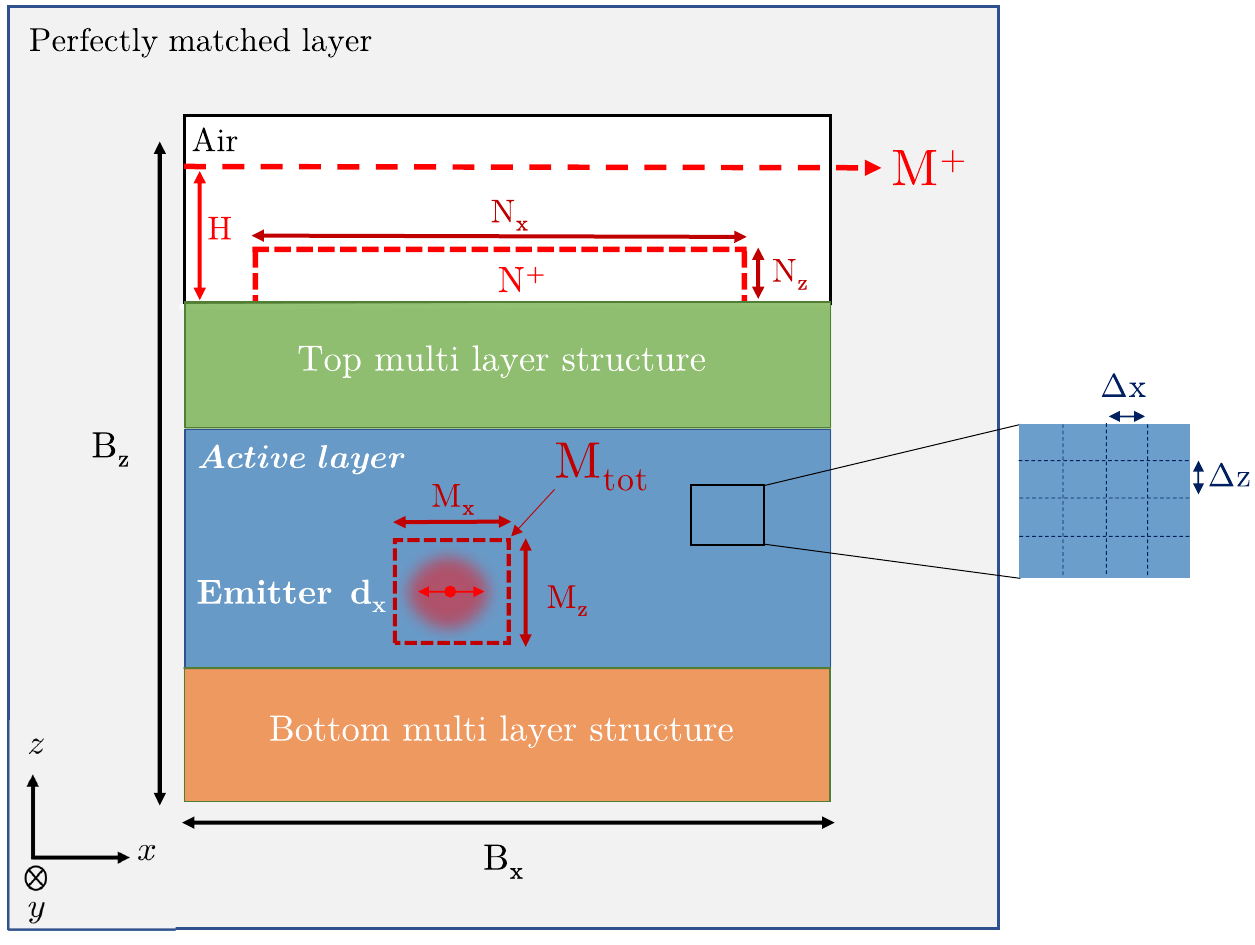}
	\caption{Introduction of relevant parameters for FDTD simulations, listed in Table~\ref{Table_FDTD} for all model cases. The dimensions of the parallelepipedic simulation box, bounded by the bold line, are ($\rm{B_{x}}$, $\rm{B_{y}}$, $\rm{B_{z}}$).  The simulation box is surrounded by a 0.5~$\upmu$m-thick perfectly matched layer. $\rm{M_{tot}}$ is a monitor of dimensions ($\rm{M_{x}}$, $\rm{M_{y}}$, $\rm{M_{z}}$) that measures the total power radiated by the dipole source $d_x$. This monitor is defined by a close surface that surrounds fully the source, without comprizing any part of the absorbing layers. Another planar monitor $\rm{M^{+}}$ with dimensions ($\rm{B_{x}}$, $\rm{B_{y}}$) is placed at a distance H above the top interface of the planar heterostructure to measure the radiated power into air, $P^{+}$. Alternatively, a monitor $\rm{N^{+}}$ shaped as a truncated parallelepiped with lateral dimensions ($\rm{N_{x}}$, $\rm{N_{y}}$) and height $\rm{N_{z}}$ can be used for structures without guided modes. Importantly, the lateral dimensions of the simulation box and of the monitors $\rm{M^{+}}$ or $\rm{N^{+}}$ should be sufficiently large as to capture entirely the upwards emission of the source.}
	\label{Fig_FDTD}
\end{figure}

Figure~\ref{Fig_FDTD} sketches our approach for the FDTD simulation of emitter’s properties in a planar heterostructure. We first define the computational domain, that is bounded by a parallelepipedic box, inside which the time-dependent Maxwell equations will be solved, after being discretized in the spatial domain. The domain should extend inside the supporting substrate as well as into the superstrate, chosen as air to comply with experiments. The simulation box is surrounded by perfectly matched layers (PMLs) to prevent spurious reflexions at boundaries. We define a simulation grid in cartesian coordinates, ensuring that the grid is fine enough to resolved adequately the smallest features of the planar stack. For emitters close to absorbing layers, the grid should also sample finely enough the emitter’s near field and its overlap with the absorber.

The main drawback of FDTD resides in its cost in computational resources and simulation time, induced by this fine meshing, all the more when the planar heterostructure contains few nanometer-thick layers.  Naming hereafter $\Delta x$,  $\Delta y$ and  $\Delta z$ the spatial grid steps and  $\Delta t$ the time step, the following constraints apply :
\begin{itemize}
	\item For multilayer stack comprising only dielectric materials, each layer must contain at least six points of the vertical grid to ensure convergence, i.e. $\Delta z < H_{\mathrm{min}}/6$, where $H_{\mathrm{min}}$ is the thickness of the thinnest layer of the stack. Importantly, this constraint becomes even more severe when the emitter is close to a strongly absorbing layer, as shown in Sec.~\ref{graphite};
	\item the lateral grid steps $\Delta x$ and $\Delta y$ must be equal to $\Delta z$ (or at most few times larger than $\Delta z$), to prevent the occurrence of artificial numerical dispersion;
	\item the time step must be small enough to satisfy the Courant-Friedrichs-Lewy numerical stability criterion which in the isotropic case reads: 
	\[
	\Delta t \leq \frac{n}{c\sqrt{\frac{1}{\Delta x^2}+\frac{1}{\Delta y^2}+\frac{1}{\Delta z^2}}}
	\]
\end{itemize}

In other words, fine meshing in the vertical direction not only increases in a cubic way the number of grid points, but also the number of simulation time steps for a given simulation. Additional information about meshing is given in Appendix (Table~\ref{Table_FDTD}). 

%% file: Sections/05-model_cases.tex
\section{Model cases} \label{model_cases}
To validate our approach, we compare the calculations of $\Gamma$ and $\Gamma^+$ using both the ACE and FDTD models across several test cases. In all cases, hBN serves as the representative 2D host material. The emitter is modeled as an in-plane dipole $\vect{d_x}$ emitting at 850~nm while the numerical aperture is  $\mathrm{NA}=1$. To assess the role of birefringence, we perform calculations for both isotropic and anisotropic hBN. For the isotropic case ($\varepsilon_\perp = \varepsilon_\parallel$), the dielectric constants are taken from Ref.~\cite{lee_refractive_nodate}, whereas for the anisotropic case ($\varepsilon_\perp \ne \varepsilon_\parallel$), we use experimental data from Ref.~\cite{segura_natural_2018}. Values are given in Table~\ref{Table_indexes} in Appendix. 

\subsection{Emitter in semi-infinite hBN} \label{semi-infinite}
\begin{figure}[h!]
	\includegraphics[width=\linewidth]{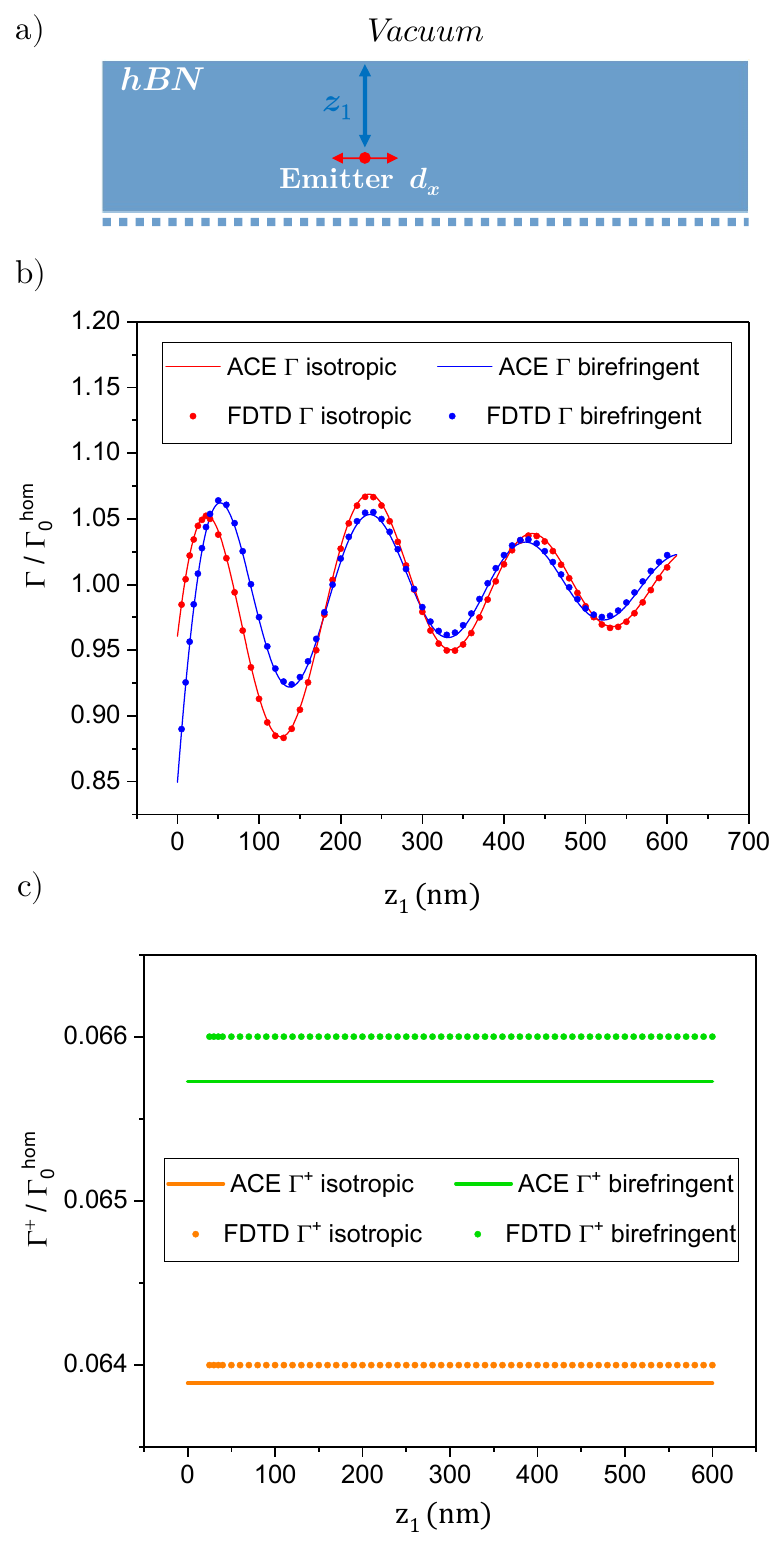}
	\caption{a) Sketch of an emitter in semi-infinite hBN. b) Total rate $\Gamma$ as a function of $z_1$. c) Collected rate $\Gamma^+$ as a function of $z_1$.}
	\label{Fig_semi_infinite}
\end{figure}

We begin by studying the simple case of an emitter with a dipole $\vect{d_x}$ embedded in a semi-infinite hBN medium (see Fig.~\ref{Fig_semi_infinite}a). The emitter is located at a depth $z_1$ from the air--hBN interface. In the ACE model, we directly apply the equations of Sec.~\ref{QEM} with $\mathscr{r}_2 = 0$ (no back reflections). Figure~\ref{Fig_semi_infinite}b-c presents the calculated $\Gamma$ and $\Gamma^+$ values. The ACE and FDTD models show perfect agreement for the total decay rate $\Gamma$, both revealing periodic oscillations due to reflection at the top interface. The ratio $\Gamma / \Gamma_0^{\rm{hom}}$ remains close to unity, as the Purcell factor is modest in this single-interface, non-absorbing structure. Accounting for hBN birefringence introduces only minor modifications (a few percent) relative to isotropic hBN at small emitter depths $z_1$.

For $\Gamma^+$, the ACE and FDTD models yield consistent values with no dependence on the depth $z_1$, while birefringence has a negligible effect on this calculation.

\subsection{Emitter in a hBN slab} \label{slab}
\begin{figure}[h!]
	\includegraphics[width=\linewidth]{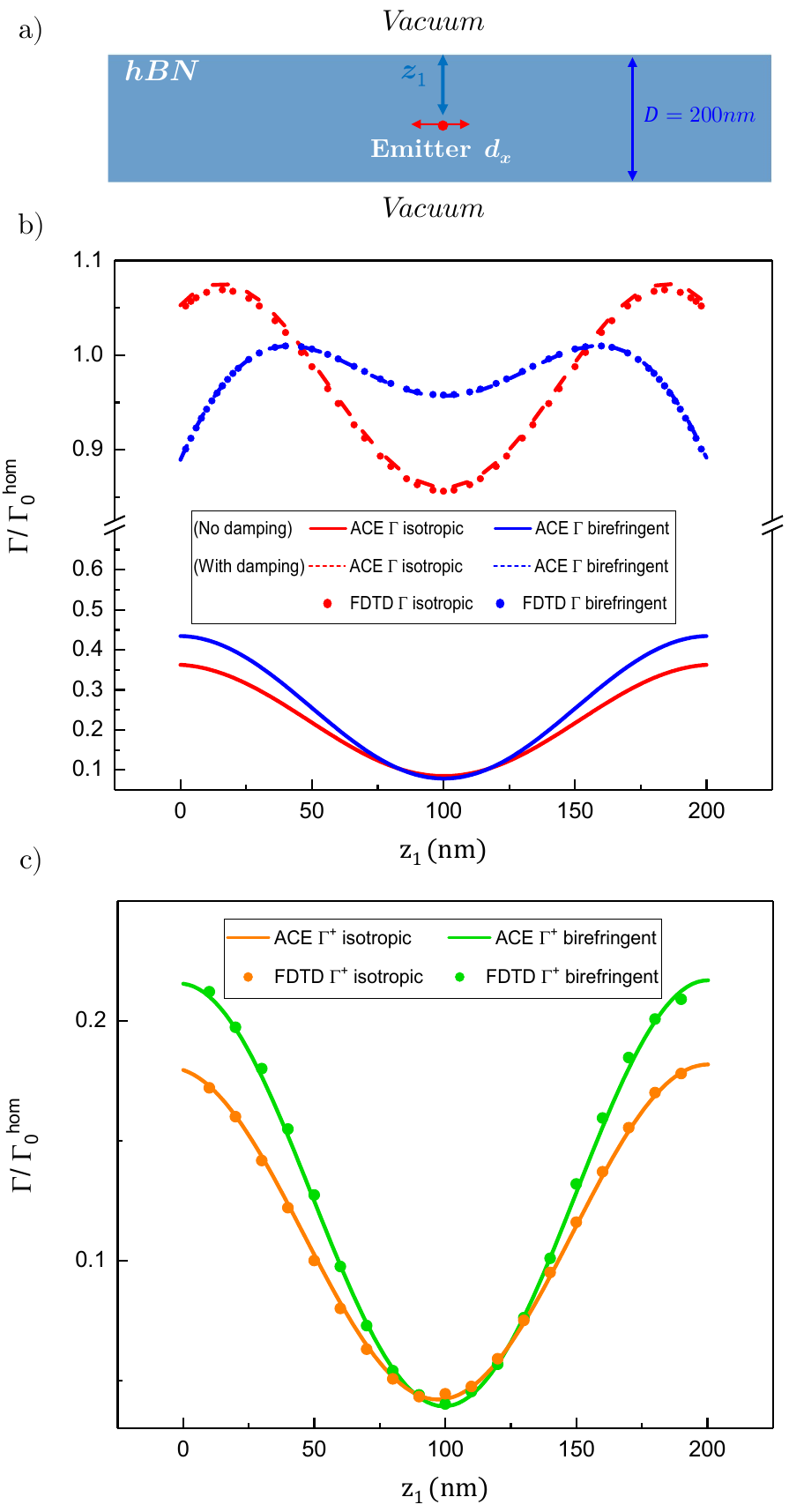}
	\caption{a) Sketch of an emitter in a hBN slab. b) Total rate $\Gamma$ and c) collected rate $\Gamma^+$ as a function of $z_1$. Dashed lines represent the results of the ACE model by adding a small imaginary part (0.001~i) to the hBN refractive index.}
	\label{Fig_slab}
\end{figure}

We now consider an emitter in a hBN slab of thickness $D = 200$~nm, with vacuum above and below (see Fig.~\ref{Fig_slab}a). This geometry is experimentally relevant for optomechanics studies of emitters embedded in suspended 2D membranes. Such a structure supports strongly guided modes, which are natively taken into account in FDTD simulations \cite{hwangDielectricFunctionScreening2007}, but require a specific treatment when emission is decomposed over a basis of modes (e.g. in the ACE model).
As shown in Fig.~\ref{Fig_slab}c, the ACE and FDTD models exhibit perfect agreement for the calculation of $\Gamma^+$. In contrast, a strong discrepancy appears between the two models for $\Gamma$ (red and blue points vs. red and blue solid lines in Fig.~\ref{Fig_slab}b). This discrepancy arises because, in this geometry, the dipole $\vect{d_x}$ couples to guided modes propagating in the plane, which are challenging to account for numerically in the ACE model. Specifically, these modes introduce poles in the denominator of the enhancement factors $\mathscr{E}_\beta$ (see Eq.~\ref{eq:Enhancement-short}), leading to numerical errors. As noted by Benisty \textit{et al.}~\cite{benisty_method_1998}, this issue can be circumvented by introducing a small imaginary component to the refractive index of the propagating medium. It allows in the numerical integration to properly handle both the principal value and $\delta$-function contributions from the pole, the latter being of importance to describe the emission process into the mode. The red and blue dashed lines in Fig.~\ref{Fig_slab}b show the ACE model results with this modification, which matches the FDTD results very well.
Finally, birefringence induces corrections of up to 15\% in both $\Gamma$ and $\Gamma^+$, justifying the need to account for this effect.

\subsection{Emitter in hBN on SiO$_2$/Si} \label{SiO2}
\begin{figure}[h!]
	\includegraphics[width=\linewidth]{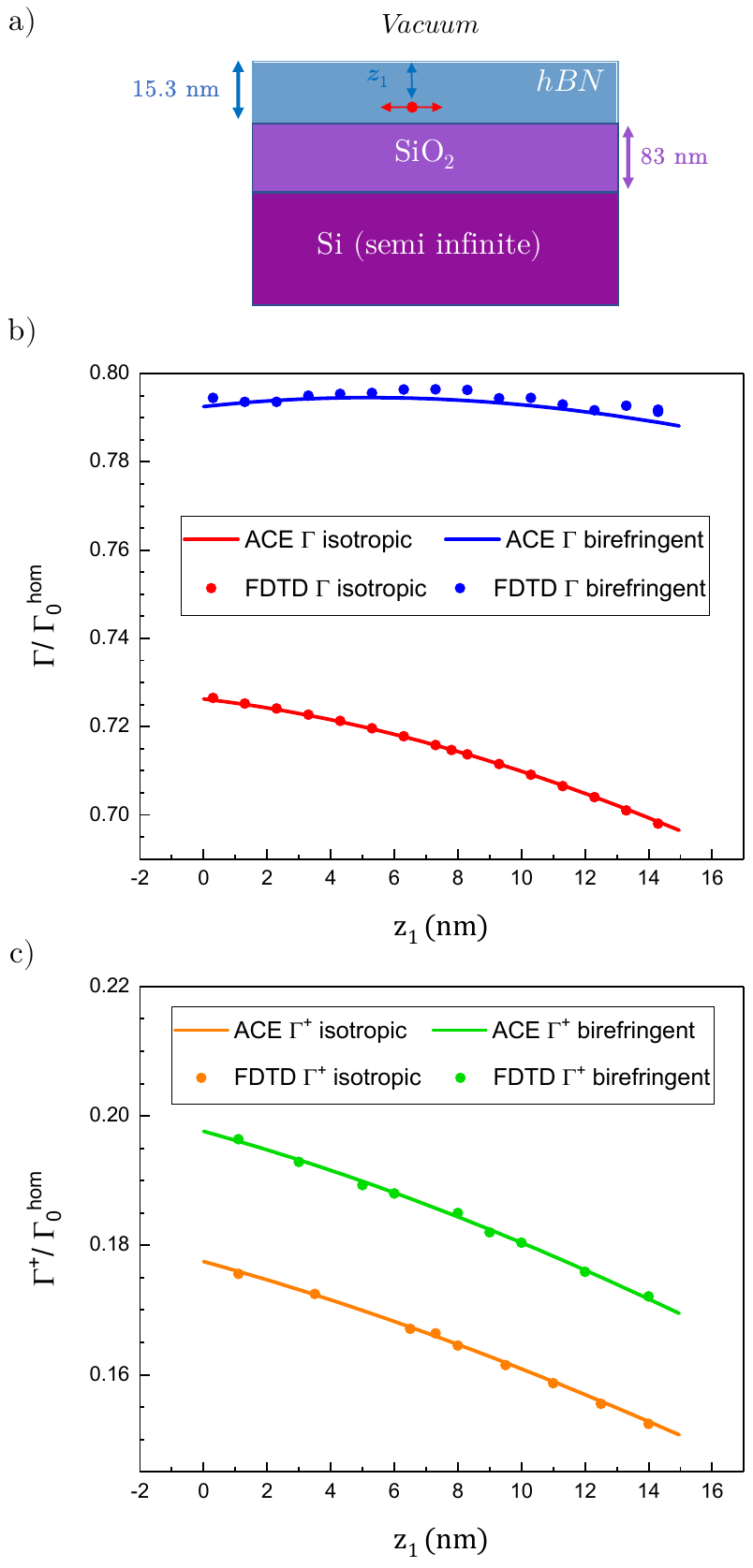}
	\caption{a) Sketch of an emitter thin hBN layer deposited on a SiO$_2$/Si substrate. b) Total rate $\Gamma$ and c) collected rate $\Gamma^+$ as a function of $z_1$.}
	\label{Fig_SiO2}
\end{figure}

We now consider a more practical structure \cite{durand_optically_2023,clua-provost_impact_2024}: an emitter embedded in a thin hBN flake deposited on a Si substrate with a SiO$_2$ layer (see Fig.~\ref{Fig_SiO2}). We use refractive index from Malitson for SiO$_2$ \cite{malitson_interspecimen_1965} and from Schinke \textit{et al.} for Si \cite{schinke_uncertainty_2015}; values are given in Table~\ref{Table_indexes} in Appendix. In this configuration, the FDTD and ACE models show nearly perfect agreement for both isotropic and anisotropic hBN. Birefringence accounts for a significant 10--15\% enhancement in both $\Gamma$ and $\Gamma^+$. As expected, the collected rate $\Gamma^+$ is strongly enhanced compared to the semi-infinite hBN case (Fig.~\ref{Fig_semi_infinite}c), due to the reflective SiO$_2$--Si interface and the nearly-optimized SiO$_2$ thickness.

\subsection{Emitter in hBN on graphite/SiO$_2$/Si} \label{graphite}
\begin{figure}[h!]
	\includegraphics[width=\linewidth]{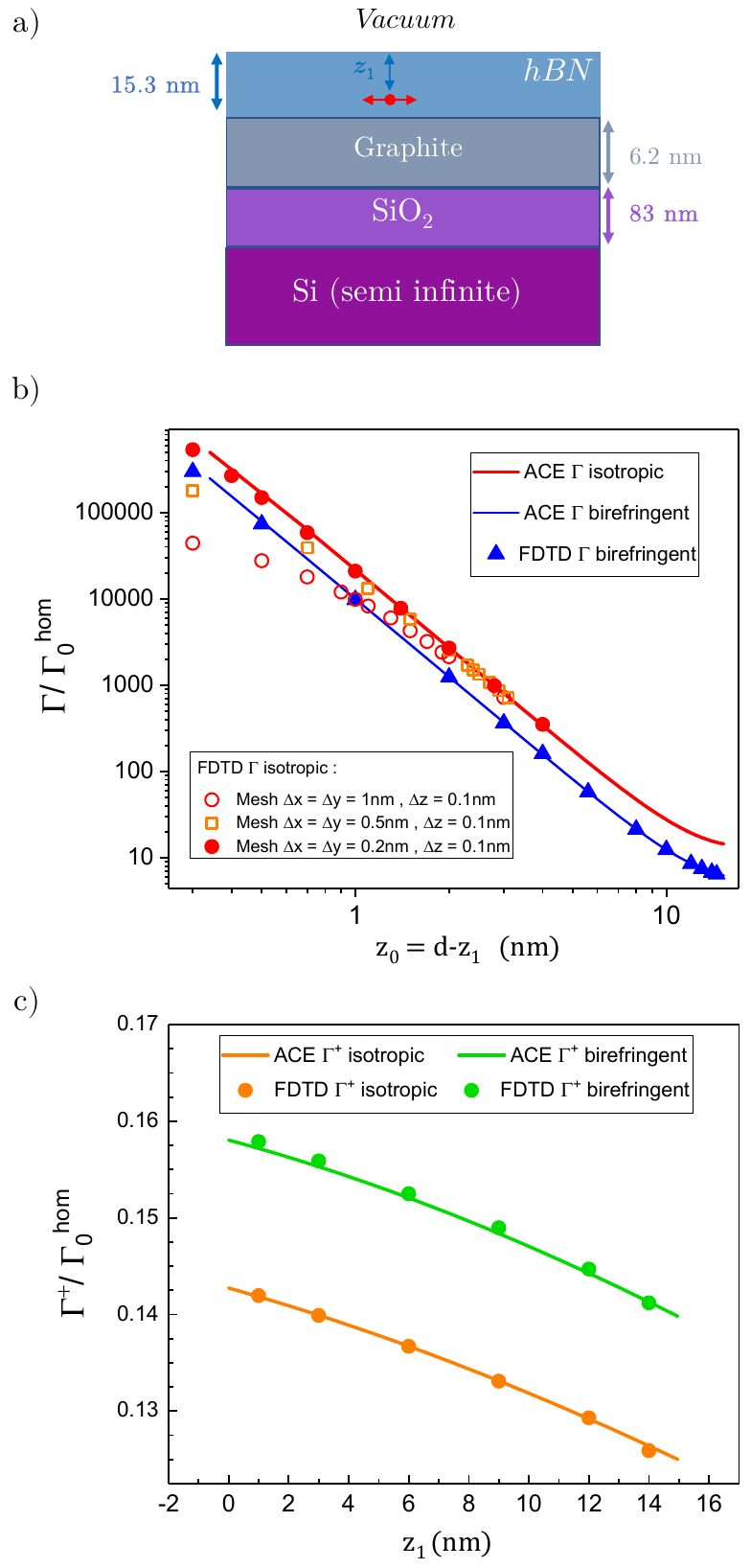}
	\caption{a) Sketch of an emitter thin hBN layer deposited on a graphite/SiO$_2$/Si substrate. b) Total rate $\Gamma$ as a function of $z_0$. c) Collected rate $\Gamma^+$ as a function of $z_1$. }
	\label{Fig_graphite}
\end{figure}

Finally, we consider the structure shown in Fig.~\ref{Fig_graphite}, where a thin graphite layer is added between the hBN and SiO$_2$. In this configuration, the emitter is in close proximity to the absorbing graphite layer, enabling significant energy transfer via FRET. We use the refractive index from Song \textit{et al.} for graphite \cite{song_broadband_2018}.

 Figure~\ref{Fig_graphite}b shows the results for the total rate $\Gamma$. In this structure, $\Gamma$ is orders of magnitude larger than in previous cases and is largely dominated by FRET. We find that $\Gamma \propto z_0^{-3}$ in the range 0.5~nm $\lesssim z_0 \lesssim$ 10~nm, as expected for FRET between a 0D emitter and a 3D acceptor. Deviations from this scaling law at large $z_0$ arise from the finite graphite thickness and interference effects at the SiO$_2$--Si interface.

Importantly, anisotropic hBN yields a total rate approximately two times smaller than the isotropic case, demonstrating that birefringence must be considered to accurately calculate the brightness of an emitter near an absorbing layer. This behavior can be understood from the equations in Sect.~\ref{QEM}: FRET contributions primarily arise from evanescent waves ($k_\parallel \gg k_1$) with $p$ polarization, which are more sensitive to $\varepsilon_\parallel$ than $\varepsilon_\perp$. 
Regarding FDTD calculations and an emitter position close to the hBN/graphite interface ($z_0<2$~nm), we see that convergence is only obtained when using a step size as small as 0.1~nm, with a strong impact of the simulation time (several hours per point). By contrast, our analytic model provides the full result in only a few seconds.

Finally, Fig.~\ref{Fig_graphite}c presents the results for $\Gamma^+$. The ACE and FDTD models show very good agreement with a slight enhancement of $\Gamma^+$ when birefringence is considered.

%% file: Sections/06-experimental_cases.tex
\section{Experimental cases} \label{Experimental_cases}
In the previous section, we demonstrated the validity of the ACE model by comparing its results with FDTD simulations. We now compare the model to experiments. Here, we use birefringent hBN as the host layer and the $V_B^-$ center as the quantum emitter. The $V_B^-$ center has an intrinsic radiative rate of $\Gamma_0^{\rm{hom}} = 10^5$~s$^{-1}$ \cite{reimers_photoluminescence_2020,ivady_ab_2020,fraunieNonradiativeEnergyTransfer2026} and a non-radiative decay rate of $\Gamma_{\rm{nr}} = 10^9$~s$^{-1}$, governed by relaxation from the excited state to a metastable state \cite{gottscholl_initialization_2020,clua-provost_spin-dependent_2024}. These values result in a very low intrinsic quantum yield, precluding the observation of single $V_B^-$ centers. Experimentally, the PL signal arises from an ensemble of $V_B^-$ centers uniformly distributed across the hBN flake. To calculate the total PL of the hBN flake, we model each hBN monolayer as containing a $V_B^-$ emitter and sum their contributions. This choice is justified for $V_B^-$ centers created by neutron irradiation (homogeneous distribution) while for ion implanted flakes, the depth distribution of centers must be considered.

In the following, we consider an excitation wavelength of 532~nm and a detection wavelength of 850~nm.

\subsection{hBN with $V_B^-$ on graphite/SiO$_2$/Si}
\begin{figure*}[b]
	\includegraphics[width=0.87\linewidth]{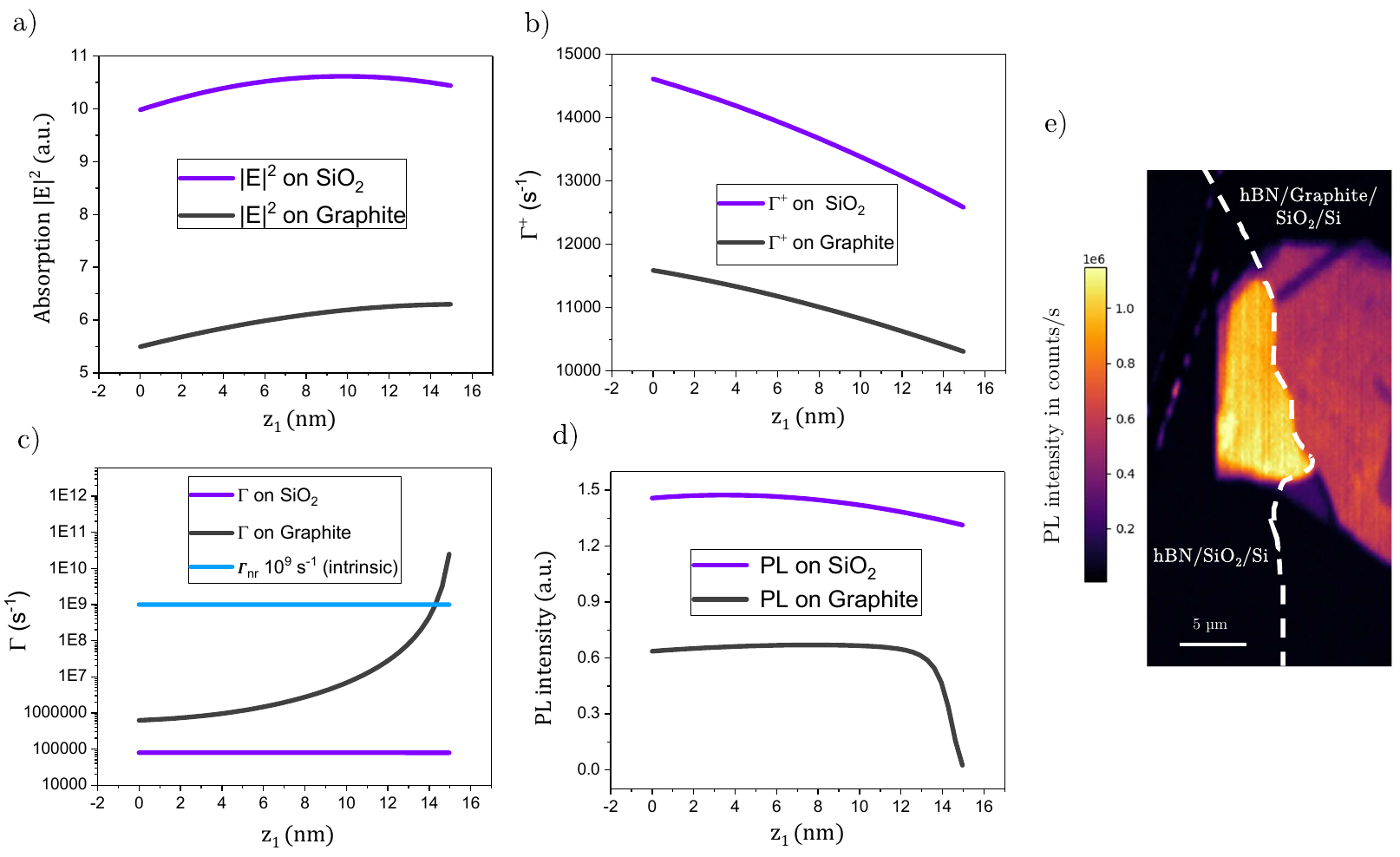}
	\caption{a) Absorption in the hBN flake as function of $z_1$. b) $\Gamma^+$ as function of $z_1$. c) $\Gamma$ and $\Gamma_{\rm{nr}}$ as function of $z_1$. d) PL intensity as function of $z_1$. e) PL raster scan of a 15.3~nm hBN flake partially deposited on a 6.2~nm graphite flake on SiO$_{2 (83\mathrm{nm})}$/Si substrate.}
	\label{Fig_PL_graphite}
\end{figure*}

The first sample consists of a 6.2~nm graphite flake deposited on a Si substrate covered by an 83~nm SiO$_2$ layer. A 15.3~nm hBN flake with $V_B^-$ centers is partially deposited on the graphite and SiO$_2$. Figure~\ref{Fig_PL_graphite}e presents the PL raster scan of the sample, collected by a microscope objective with NA = 0.82, revealing a 45\% PL quenching for the hBN flake covering the graphite with respect to the part directly deposited on SiO$_2$.

Our simulations explain the origins of this quenching. Figure~\ref{Fig_PL_graphite}a shows the optical field amplitude $|E|^2$, which is proportional to the absorption as a function of the $V_B^-$ center position in the hBN flake. The absorption in the hBN flake is reduced by nearly a factor of two on graphite compared to on SiO$_2$, due to the reduced impact of the SiO$_2$--Si reflective interface. Figure~\ref{Fig_PL_graphite}b shows the results for $\Gamma^+$, revealing a 20\% reduction in the collected rate on graphite. Figure~\ref{Fig_PL_graphite}c presents the total rate $\Gamma$. As previously shown in Fig.~\ref{Fig_graphite}b, $\Gamma$ is orders of magnitude larger on graphite and increases strongly for emitters near the graphite due to FRET. However, to determine its influence on the PL intensity, we must compare $\Gamma$ with $\Gamma_{\rm{nr}}$. As shown in Fig.~\ref{Fig_PL_graphite}c, $\Gamma$ is significantly lower than $\Gamma_{\rm{nr}}$ except for emitters in close proximity to the graphite ($z_1 \gtrsim 13$~nm). Thus, FRET plays a minor role in the PL quenching for this hBN flake.

Finally, Fig.~\ref{Fig_PL_graphite}d shows the PL calculated from Eq.~\ref{PLi}. The PL on graphite is reduced by a factor of nearly two for emitters at $z_1 \lesssim 13$~nm, and by a larger factor for $z_1 \gtrsim 13$~nm due to FRET. Summing the PL contributions from each monolayer, we obtain a total quenching of 57\%, consistent with the experimental value in Fig.~\ref{Fig_PL_graphite}e.

\subsection{hBN with $V_B^-$ on metal}
\begin{figure*}[t]
	\includegraphics[width=0.87\linewidth]{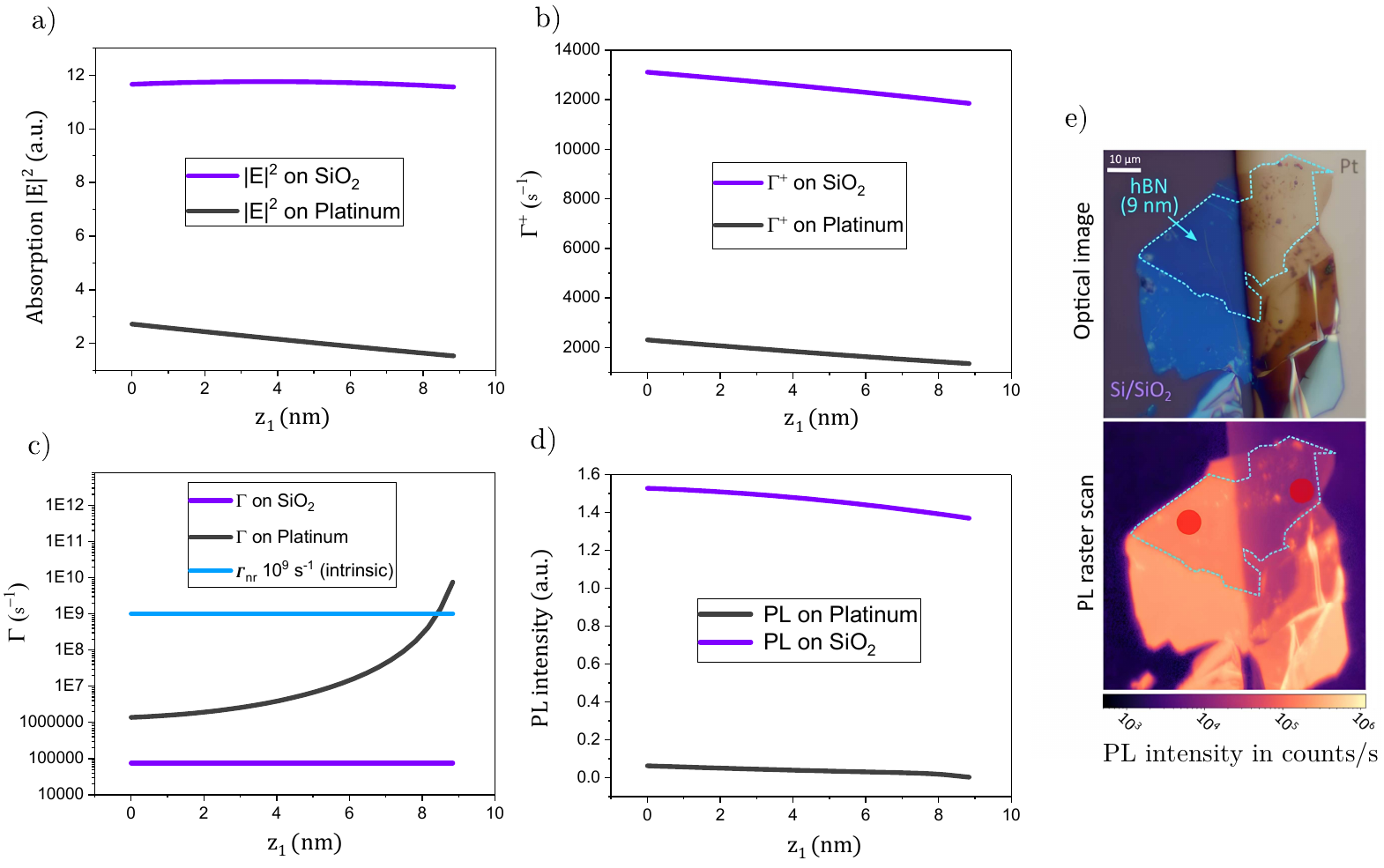}
	\caption{a) Absorption in the hBN flake as function of $z_1$. b) $\Gamma^+$ as function of $z_1$. c) $\Gamma$ and $\Gamma_{\rm{nr}}$ as function of $z_1$. d) PL intensity as function of $z_1$. e) PL raster scan of a 9~nm hBN flake partially deposited on a Pt and on a 83 nm-thick SiO$_2$ layer on Si substrate. The complex refractive index of Pt is taken from \cite{rakic_optical_1998}.}
	\label{Fig_PL_Pt}
\end{figure*}

We now consider the sample of Fig.~\ref{Fig_PL_Pt}e, where a thin 9~nm hBN flake with $V_B^-$ centers is partially deposited on an 83~nm SiO$_2$/Si substrate and on a thick platinum layer. Experimentally, we observe a strong PL quenching of 94\% when the hBN flake contacts the Pt.

The simulation of Figure~\ref{Fig_PL_Pt}a shows that the absorption is reduced by nearly a factor of five when the flake is deposited on Pt, due to destructive interference at the hBN--Pt interface. Figure~\ref{Fig_PL_Pt}b shows that the collected rate is also strongly reduced by a factor of six on Pt. As with the graphite case, the total rate $\Gamma$ is strongly influenced by the Pt but remains negligible compared to $\Gamma_{\rm{nr}}$, except for emitters in close proximity to Pt. Finally, the total PL from the flake is quenched by 98\% (Fig.~\ref{Fig_PL_Pt}d), in good agreement with the experimental value.

\begin{figure}[h]
	\includegraphics[width=\linewidth]{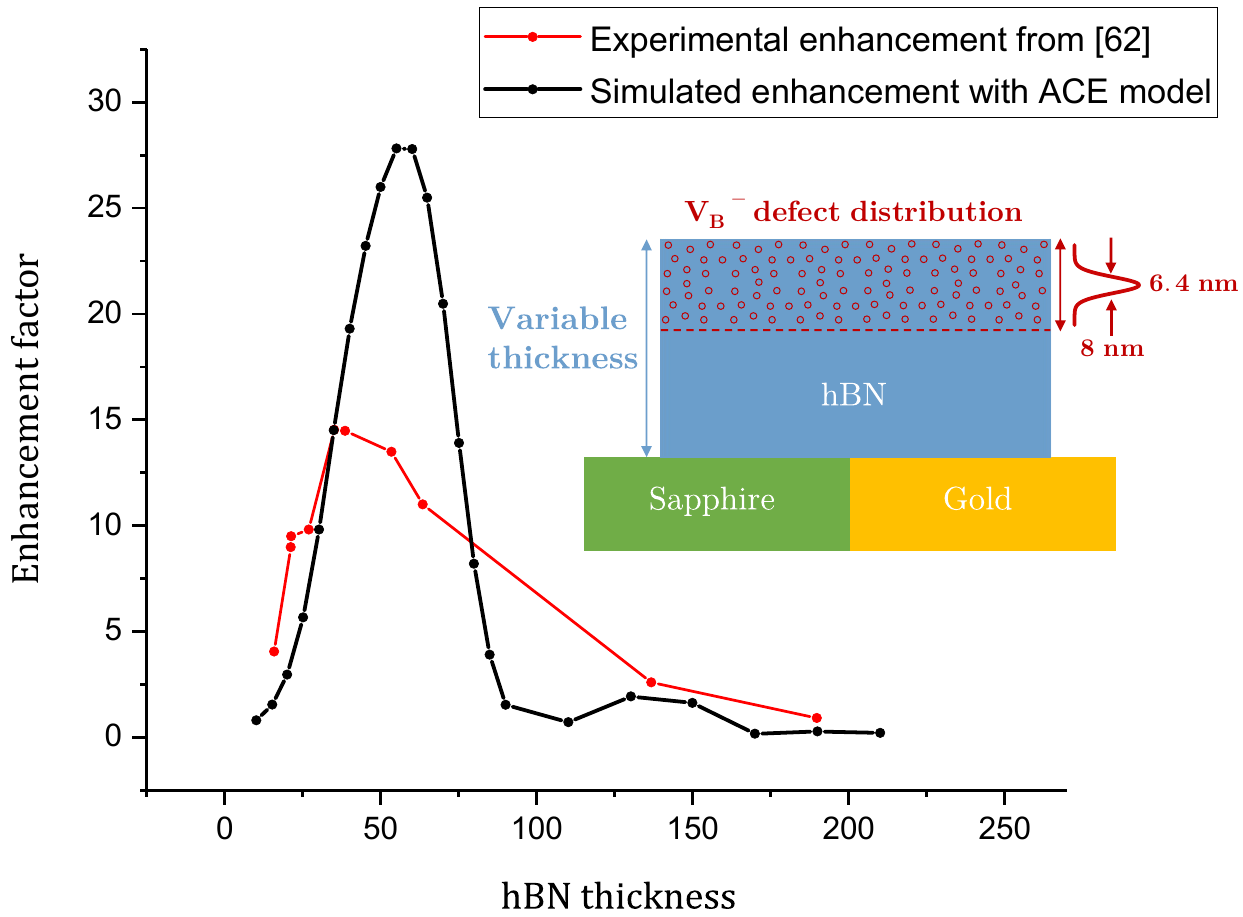}
	\caption{PL enhancement factor between a hBN flake deposited on gold and on sapphire. The insert is a sketch of the simulated sample: the $V_B^-$ centers are distributed around a 6.4~nm depth with a 8~nm width based on SRIM simulations from \cite{gao_high-contrast_2021}. NA=0.9 is used for this calculation. The complex refractive index of Au is taken from \cite{rakic_optical_1998}.}
	\label{Fig_Gao}
\end{figure}

At first glance, our results appear to contradict the study of Gao \textit{et al.} \cite{gao_high-contrast_2021}, which observed a strong PL enhancement for a hBN flake deposited on gold compared to the same flake on sapphire. This enhancement was attributed by the authors to plasmonic effects. However, our ACE model demonstrates that it is more likely a pure interference effect enhancing both absorption and light collection, particularly at specific hBN thicknesses. In contrast to our previous cases, where $V_B^-$ centers were homogeneously distributed throughout the hBN flake, here they were created by ion implantation at an average depth of 6.4~nm with a dispersion of 8~nm according to SRIM (Stopping and Range of Ions in Matter) simulations. Figure~\ref{Fig_Gao} compares the simulated and experimental PL enhancement for this structure. Our model qualitatively reproduces the experimental data, showing an enhancement centered around a flake thickness of ~50~nm. The smaller amplitude observed in experiments may be due to the roughness of the gold surface, which leads to light scattering, or uncertainties in the depth distribution of emitters calculated by SRIM.

\begin{figure}[h]
	\includegraphics[width=\linewidth]{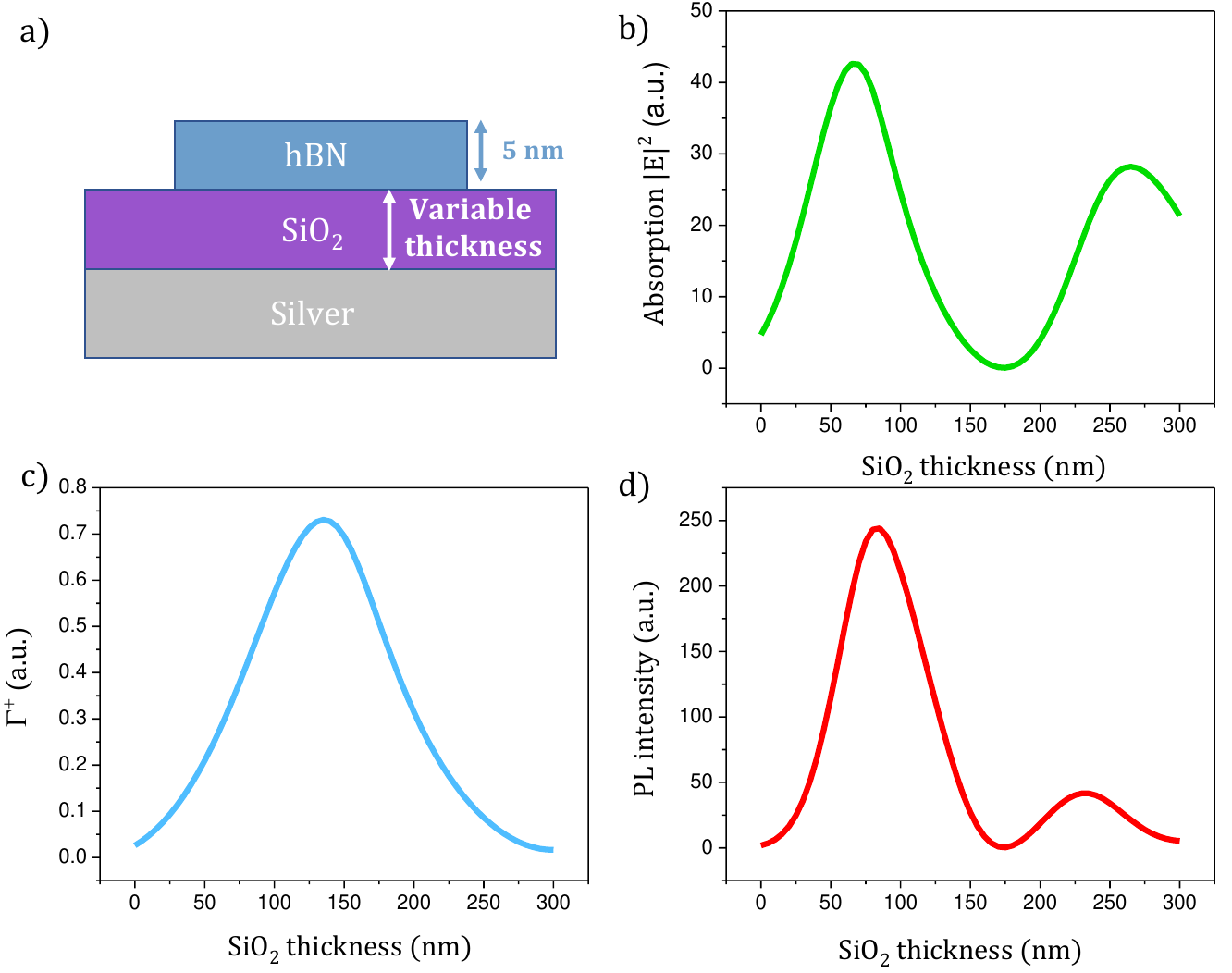}
	\caption{a) Sketch of the structure combining a thin hBN flake and a silver coplanar waveguide separated by a SiO$_2$ spacer. b) Simulation of the average absorption in the hBN flake as function of the spacer thickness. c) Simulation of the average collected rate in the hBN flake as function of the spacer thickness. d) Total PL intensity as a function of the spacer thickness. NA=0.95 is used in this calculation. The complex refractive index of Ag is taken from \cite{johnson_optical_1972}.}
	\label{Fig_CPW}
\end{figure}

The last two examples demonstrate that a metallic layer beneath the emitters can either strongly quench or enhance the PL intensity. For quantum sensing with $V_B^-$ centers, a very thin hBN active layer ($\lesssim$5~nm) is required to maintain close proximity between the sensor and the sample for effective probing. Additionally, a radio-frequency (RF) wave must be applied to enable optical detection of magnetic resonance (ODMR). The optimal geometry for the RF antenna involves depositing the hBN sensor on a coplanar waveguide, ensuring the RF magnetic field is perpendicular to the $V_B^-$ spins. However, as shown in Fig.~\ref{Fig_PL_Pt}, depositing a very thin hBN flake directly onto the metal results in strong PL quenching, incompatible with efficient sensitivity. To combine a coplanar waveguide with enhanced brightness, we can insert a dielectric spacer between the metallic layer and the hBN sensor. Our ACE model allows optimization of the spacer thickness. Figure~\ref{Fig_CPW} presents simulations of the absorption, collection rate, and PL intensity for a 5~nm thick hBN flake with $V_B^-$ centers deposited on a variable-thickness SiO$_2$ spacer on a silver layer. Silver serves as both the coplanar waveguide and optical mirror, chosen for its high reflection coefficient at both excitation and detection wavelengths. We find that absorption is maximized at SiO$_2$ thicknesses of 56~nm and 237~nm, the collection rate is maximized at 135~nm, and the total PL intensity is optimized at 75~nm.

%% file: Sections/07-conclusion.tex
\section{Conclusion} \label{conclusion}
In conclusion, we have developed a versatile ACE model that simulates the PL intensity of quantum emitters in van der Waals heterostructures. We demonstrated that birefringence plays a significant role, particularly when emitters experience strong FRET due to proximity to absorbing layers. Our model can replace time-consuming FDTD simulations, enabling direct comparisons of emitter brightness in any planar structure. We anticipate that our model will be particularly useful for 2D quantum sensing, where spin defects in ultra-thin 2D layers are in direct contact with the sample for probing. In particular, if the sample to be probed is metallic—as is the case for most van der Waals magnets—the emitter may experience strong PL quenching due to reduced absorption, a reduced collection rate, and non-radiative FRET effects. However, FRET can be neglected for emitters with low intrinsic quantum yield, such as $V_B^-$ centers in hBN, and negative effects on absorption and collection can be mitigated if the sample consists of only a few layers. Therefore, our work unveils and provides strategies to optimize 2D quantum sensors based on optical detection.
\linebreak

%% file: Sections/08-acknowledgements.tex
\\
\textit{Aknowledgements:}
This work was supported by Agence Nationale de la Recherche funding under the program ESR/EquipEx+ (grant number ANR-21-ESRE-0025), ANR QFoil (ANR-23-QUAC-0003), the grant NanoX n$^\circ$ ANR-17-EURE-0009 in the framework of the "Programme des Investissements d’Avenir", the Institute for Quantum Technologies in Occitanie through the project 2D-QSens and QuantEdu France. JHE and TP acknowledge the support from the National Science Foundation, award number 2413808, for hBN crystal growth. Neutron irradiation of the hBN crystals was supported by the U.S. Department of Energy, Office of Nuclear Energy under DOE Idaho Operations Office Contract DE-AC07- 05ID14517 as part of a Nuclear Science User Facilities award (23-4683 DOI 10.46936/NSUF/60019038). The samples have been fabricated using the Exfolab platform.

%% file: Sections/09-Appendix.tex
\section*{Appendix} \label{Appendix}

\begin{table*}[h] 
	\centering
		\begin{tabular}{|l|c|c|}
		\hline
		% Première ligne : Première cellule vide, puis texte en gras
		& $\varepsilon$\text{(532~nm)} & $\varepsilon$\text{(850~nm)} \\
		\hline
		% Ligne 2
		hBN isotropic \cite{lee_refractive_nodate} & 4.9802 & 4.7498 \\
		\hline
		% Ligne 3
		hBN birefringent (o) \cite{seguraNaturalOpticalAnisotropy2018} & 5.2819 & 5.0394 \\
		\hline
		% Ligne 4
		hBN birefringent (e) \cite{seguraNaturalOpticalAnisotropy2018} & 2.5620 & 2.5198 \\
		\hline
		% Ligne 5
		SiO$_2$ \cite{malitson_interspecimen_1965} & 2.1336 & 2.1098 \\
		\hline
		% Ligne 6
		Si \cite{schinke_uncertainty_2015} & 17.1849+0.2804$\mathrm{i}$ & 13.23312+0.0252$\mathrm{i}$ \\
		\hline
		% Ligne 7
		Graphite \cite{song_broadband_2018} & 5.2343+5.7376$\mathrm{i}$ & 4.7646+7.4227$\mathrm{i}$ \\
		\hline
		% Ligne 8
		Pt \cite{rakic_optical_1998} & -8.8893+14.7225$\mathrm{i}$ & -17.5757+31.1039$\mathrm{i}$ \\
		\hline
		% Ligne 9
		Au \cite{rakic_optical_1998} & -4.6810+2.4266$\mathrm{i}$ & -28.2693+1.7456$\mathrm{i}$ \\
		\hline
		% Ligne 10
		Ag \cite{johnson_optical_1972} & -11.7551+0.3704$\mathrm{i}$ & -35.5851+0.4772$\mathrm{i}$ \\
		\hline
		% Ligne 11
		Sapphire \cite{malitson_refraction_1962} & 3.1389 & 3.0937 \\
		\hline
	\end{tabular}
	\caption{Dielectric constants used in this work.}
	\label{Table_indexes}
\end{table*}

%htbp

\begin{table*}[b]
	\centering
	\renewcommand{\arraystretch}{1.6}
	\setlength{\tabcolsep}{8pt}
	\setlength{\arrayrulewidth}{0.5pt}	
	\begin{tabular}{|c l|c|c|c|c|c|c|c|c|c|}

		\hline
		
		\multicolumn{2}{|c|}{Model case}
		& $\rm{B_{x}}$, $\rm{B_{y}}$
		& $\rm{B_{z}}$
		& $\Delta x,\Delta y$
		& $\Delta z$
		& $\rm{M_{x}}$, $\rm{M_{y}}$
		& $\rm{M_{z}}$
		& $\rm{H}$
		& $\rm{N_{x}}$, $\rm{N_{y}}$
		& $\rm{N_{z}}$
		\\ \hhline{|*{11}{-}|}
		
		% ================= V.A =================
		\multirow[c]{2}{*}{\ref{semi-infinite}}
		& $\Gamma$
		& 0.4 $\upmu$m
		& $z_1+0.5$ $\upmu$m
		& $5\,\mathrm{nm}$
		& $2\,\mathrm{nm}$
		& 0.2 $\upmu$m
		& 0.2 $\upmu$m
		& \graycell
		& \graycell
		& \graycell
		\\ \hhline{|~*{10}{-}|}
		
		& $\Gamma^+$
		& 9 $\upmu$m
		& $z_1+0.5$ $\upmu$m
		& $15\,\mathrm{nm}$
		& $5\,\mathrm{nm}$
		& \graycell
		& \graycell
		& \graycell
		& 8 $\upmu$m
		& 0.3 $\upmu$m
		\\ \hhline{|*{11}{-}|}
		
		% ================= V.B =================
		\multirow[c]{2}{*}{\ref{slab}}
		& $\Gamma$
		& 0.8 $\upmu$m
		& 0.4 $\upmu$m
		& $2.5\,\mathrm{nm}$
		& $2\,\mathrm{nm}$
		& 0.3 $\upmu$m
		& 0.3 $\upmu$m
		& \graycell
		& \graycell
		& \graycell
		\\ \hhline{|~*{10}{-}|}
		
		& $\Gamma^+$
		& 16 $\upmu$m
		& 1.2 $\upmu$m
		& $10\,\mathrm{nm}$
		& $5\,\mathrm{nm}$
		& \graycell
		& \graycell
		& 0.48 $\upmu$m
		& \graycell
		& \graycell
		\\ \hhline{|*{11}{-}|}
		
		% ================= V.C =================
		\multirow[c]{2}{*}{\ref{SiO2}}
		& $\Gamma$
		& $200\,\mathrm{nm}$
		& $160\,\mathrm{nm}$
		& $1\,\mathrm{nm}$
		& $0.2\,\mathrm{nm}$
		& $60\,\mathrm{nm}$
		& $40\,\mathrm{nm}$
		& \graycell
		& \graycell
		& \graycell
		\\ \hhline{|~*{10}{-}|}
		
		& $\Gamma^+$
		& 7 $\upmu$m
		& 0.5 $\upmu$m
		& $4\,\mathrm{nm}$
		& $0.8\,\mathrm{nm}$
		& \graycell
		& \graycell
		& \graycell
		& 6 $\upmu$m
		& 0.2 $\upmu$m
		\\ \hhline{|*{11}{-}|}
		
		% ================= V.D =================
		\multirow[c]{2}{*}{\ref{graphite}}
		& $\Gamma$
		& $100\,\mathrm{nm}$
		& $60\,\mathrm{nm}$
		& $0.2\,\mathrm{nm}$
		& $0.1\,\mathrm{nm}$
		& $60\,\mathrm{nm}$
		& $40\,\mathrm{nm}$
		& \graycell
		& \graycell
		& \graycell
		\\ \hhline{|~*{10}{-}|}
		
		& $\Gamma^+$
		& 7 $\upmu$m
		& 0.5 $\upmu$m
		& $3\,\mathrm{nm}$
		& $0.3\,\mathrm{nm}$
		& \graycell
		& \graycell
		& \graycell
		& 6 $\upmu$m
		& 0.2 $\upmu$m
		\\ \hhline{|*{11}{-}|}
		
	\end{tabular}
	\caption{Values of the FDTD parameters that have been used for the model cases studies presented in section \ref{model_cases}. The FDTD parameters have been defined in Fig.~\ref{Fig_FDTD}. We have used a uniform mesh in \ref{semi-infinite} and \ref{slab}. For \ref{SiO2} and \ref{graphite}, an adaptative mesh has been used; we indicate in this case the smallest values for $\Delta x$, $\Delta y$  and $\Delta z$, that are used in the thinnest layer of the structure.}
	\label{Table_FDTD}
\end{table*}